\documentclass[]{aastex701}

\usepackage{natbib}
\usepackage{filecontents}
\usepackage{amsmath}
\usepackage{ulem}
\usepackage{graphicx}
\usepackage{threeparttable}
\usepackage{xcolor}

\definecolor{red}{cmyk}{0.2, 0.9, 0.6, 0.4}

\begin{document}

\title{Origin of Venus’ Clouds Investigated with a Cloud Microphysics Model}

\author[orcid=0000-0001-5148-6248]{Hiroki Karyu}
\affiliation{Earth Life Science Institute, Institute of Science Tokyo, Tokyo, Japan}
\affiliation{Royal Belgian Institute for Space Aeronomy (BIRA-IASB), Brussels, Belgium}
\email[show]{karyu@elsi.jp}  

\author[orcid=0000-0003-4789-4737]{Takeshi Kuroda} 
\affiliation{Department of Geophysics, Tohoku University, Sendai, Japan}
\affiliation{Division for the Establishment of Frontier Sciences of Organization for Advanced Studies, Tohoku University, Sendai, Japan}
\affiliation{National Institute of Information and Communications Technology, Koganei, Japan}
\email{tkuroda@tohoku.ac.jp}  

\author[orcid=0000-0002-7326-8492]{Anni Määttänen}
\affiliation{LATMOS/IPSL, Sorbonne Université, UVSQ Université Paris-Saclay, CNRS, Paris, France}
\email{anni.maattanen@latmos.ipsl.fr}  

\author[orcid=0000-0001-5359-7179]{Arnaud Mahieux}
\affiliation{Royal Belgian Institute for Space Aeronomy (BIRA-IASB), Brussels, Belgium}
\affiliation{Department of Aerospace Engineering and Engineering Mechanics, The University of Texas at Austin, TX, USA}
\affiliation{SSC Space Services for the European Space Agency, Madrid, Spain}
\email{arnaud.mahieux@aeronomie.be}  

\author[orcid=0000-0002-5608-7438]{Sébastien Viscardy}
\affiliation{Royal Belgian Institute for Space Aeronomy (BIRA-IASB), Brussels, Belgium}
\email{sebastien.viscardy@gmail.com}  

\author[orcid=0000-0001-5685-9736]{Naoki Terada}
\affiliation{Department of Geophysics, Tohoku University, Sendai, Japan}
\email{teradan@tohoku.ac.jp}  

\author[orcid=0000-0001-7445-3027]{Séverine Robert}
\affiliation{Royal Belgian Institute for Space Aeronomy (BIRA-IASB), Brussels, Belgium}
\email{severine.robert@aeronomie.be}  

\author[orcid=0000-0001-8940-9301]{Ann Carine Vandaele}
\affiliation{Department of Geophysics, Tohoku University, Sendai, Japan}
\affiliation{Royal Belgian Institute for Space Aeronomy (BIRA-IASB), Brussels, Belgium}
\email{ann-carine.vandaele@aeronomie.be}  

\author[orcid=0000-0002-3437-4911]{Michel Crucifix}
\affiliation{Earth and Life Institute, Université Catholique de Louvain, Louvain-la-Neuve, Belgium}
\email{michel.crucifix@uclouvain.be}

\begin{abstract}

The cloud formation process is key to understanding various atmospheric processes on Venus, including radiative transfer, atmospheric dynamics, and chemistry. However, the evolution of these clouds—from nm-scale nuclei to the massive cloud deck composed of µm-sized particles—remains poorly understood. Here, we construct a one-dimensional cloud microphysics model to simulate nucleation processes by incorporating three primary nuclei sources: S$_8$ vapor, sulfuric acid vapor, and meteoric smoke particles. Unlike existing models that typically rely on predefined nucleation rates, our framework calculates these rates using homogeneous nucleation theory. The simulation results show that sufficient nuclei form through homogeneous nucleation to reproduce the observed cloud structure. We found that $\sim$90\% of the simulated clouds can be traced back to the homogeneous nucleation of sulfur allotrope particles and the subsequent heterogeneous nucleation that produces sulfuric acid aqueous solution droplets with sulfur core. The lower haze particles contribute to the remaining $\sim$10\% of cloud formation, and the homogeneous nucleation of sulfuric acid makes a minimal contribution. Without the sulfur allotrope, the total cloud opacity decreases by $\sim$40\%, and the simulated cloud structure greatly deviates from the observations, suggesting its primary importance in cloud formation. Furthermore, our results suggest that sulfur allotrope particles can form in the cloud layer, which may provide an explanation for the crystalline particles observed by the Pioneer Venus Large Probe. To better understand cloud formation, we strongly recommend measurements of physical properties of S$_8$, such as its saturation vapor pressure and the contact angle of liquid sulfuric acid on solid S$_8$. 

\end{abstract}



\section{Introduction} \label{sec:intro}

The clouds of Venus fundamentally shape its atmosphere. They exert a strong net cooling effect due to their high albedo \citep{Limaye_2018_SSRv}. The intricate interactions between cloud processes and global circulation determine the distribution of the clouds themselves and of atmospheric trace gases \citep{Ando_2020_JGRPlanets, Karyu_2023_JGRPlanets, Stolzenbach_2023_Icarus, Shao_2024_JGRPlanets, Kuwayama_2025_JGRPlanets}. Furthermore, recent studies suggest that the multiphase chemistry within cloud droplets, specifically the uptake of sulfur dioxide (SO$_2$), plays an important role in the planet’s atmospheric chemistry \citep{Rimmer_2021_PSJ, Ubukata_2025_ACSEarthSpaceChem}. Therefore, a deeper understanding of Venus’ atmospheric radiative transfer, material distribution, and chemistry requires a thorough knowledge of its cloud formation and maintenance processes.

Accordingly, the clouds have been an important target of in-situ measurements and remote observations. The standard model of the cloud structure was established from multiple probe measurements, including those by VeGa \citep{Gnedykh_1987_KosmIssled}, Venera \citep{Marov_1980_Icarus}, and Pioneer Venus (PV) \citep{Knollenberg_1980_JGR}. This structure consists of three distinct layers characterized by different particle size distributions \citep{Knollenberg_1980_JGR, Titov_2018_SSRv}. The lower and middle cloud layers (48–57 km) have a trimodal distribution with median and mean particle radii of 0.15–0.2 µm (Mode 1), 1–1.3 µm (Mode 2), and $\sim$3.5 µm (Mode 3). The upper cloud layer (57–70 km) is bimodal, containing only Mode 1 and Mode 2 particles. Below these layers, Mode 1 particles composed of involatile material and forming the lower haze, have been detected down to $\sim$30 km \citep{Knollenberg_1980_JGR, Titov_2018_SSRv}. More recently, observations by the SPICAV (UV, IR, and SOIR) instrument aboard Venus Express (VEx) revealed that an upper haze layer extends above the main clouds to an altitude of $\sim$100 km \citep{Luginin_2016_Icarus, Luginin_2024_Icarus, Takagi_2019_EPS, Wilquet_2009_JGR, Wilquet_2012_Icarus}. \added{In addition, it has been suggested that this haze layer exhibits bimodality consisting of Mode 1 and Mode 2 particles \citep{Wilquet_2009_JGR, Luginin_2024_Icarus}. }\citet{Titov_2018_SSRv} provide a comprehensive review of Venus cloud observations.

One-dimensional (1-D) cloud microphysics models have been used to understand the observed cloud structure and particle size distribution. \citet{Toon_1982_Icarus} suggested that Mode 1 particles in the upper cloud layer are composed of sulfur allotropes. The interaction between convective activity and cloud formation in the lower and middle cloud layers has also been extensively studied \citep{Imamura_2001_JAtmosSci, James_1997_Icarus, McGouldrick_2007_Icarus}. Other models, extending to 100 km, have investigated the formation of the upper haze layer \citep{Gao_2014_Icarus, Karyu_2024_PSJ}. The dependence of cloud formation on microphysical parameters, such as coagulation efficiency, has also been explored \citep{McGouldrick_2017_EPS, McGouldrick_2023_PSJ}. These modeling studies undoubtedly advanced our understanding of the observed characteristics of Venus' clouds and their variation mechanism. However, the fundamental origin of Venus’ clouds remains poorly understood because the initial step of cloud formation—nucleation—has been insufficiently explored.


Cloud formation does not occur spontaneously but requires nuclei onto which vapor can condense. For example, nuclei can be supplied from external sources, such as dust from the surface and cosmic dust. In addition, nuclei can form through the clustering of condensable vapor under supersaturated conditions, a process known as homogeneous nucleation \citep{Pruppacher_2010_Book}. Based on the current understanding of Venus’ atmosphere, three types of nuclei are hypothesized to exist. First, lower haze particles serve as externally provided nuclei for the main cloud layer \citep{Knollenberg_1980_JGR}. A microphysics model study by \citet{Karyu_2026_NatAstron} recently showed that this lower haze is likely to originate from cosmic dust ablation and is primarily composed of olivine-like material. Second, sulfur allotrope particles form via homogeneous nucleation from sulfur allotrope vapor produced by photochemistry or thermochemistry \citep{Krasnopolsky_2007_Icarus, Krasnopolsky_2012_Icarus, Zhang_2012_Icarus}. Third, H$_2$SO$_4$-H$_2$O particles form through binary homogeneous nucleation \citep{Maattanen_2018_JGR}.

The first and second types serve as condensation sites onto which H$_2$SO$_4$ \added{and H$_2$O} vapors subsequently condense via heterogeneous nucleation to form droplets. Because these particles precede and enable droplet formation rather than being droplets themselves, we refer to them collectively as condensation nuclei (CN), following the terminology of previous studies \citep{Imamura_2001_JAtmosSci, McGouldrick_2007_Icarus, McGouldrick_2017_EPS, McGouldrick_2023_PSJ}. The third type, by contrast, is not a CN in this sense, since H$_2$SO$_4$-H$_2$O particles are themselves liquid droplets from the moment of their formation.

Two key questions concerning nucleation on Venus remain unresolved. First, it is unclear whether homogeneous nucleation alone can supply sufficient nuclei to sustain the observed cloud amount. Second, the relative contributions of the three particle sources to cloud formation remain unknown. These gaps persist because most previous studies assumed a predefined sulfur allotrope CN production rate to reproduce the observed cloud structure, whereas only a few exceptions have explicitly modeled nucleation processes. \citet{Toon_1982_Icarus} modeled the homogeneous nucleation of sulfur allotrope gases. However, their primary objective was to investigate these allotropes as a possible UV absorber, and the simulated cloud structure was not consistent with observations. \citet{McGouldrick_2017_EPS} and \citet{McGouldrick_2023_PSJ} investigated the effect of H$_2$SO$_4$ homogeneous nucleation on cloud structure but used a predefined production rate for sulfur allotrope CN. Moreover, the nucleation parameterization in that study was developed for terrestrial conditions \citep{Vehkamaki_2002_JGR} and does not fully match Venus' atmospheric conditions. 

To address these gaps, we have developed a new cloud microphysics model that explicitly includes sulfur allotrope vapor and its homogeneous nucleation. This paper is organized as follows. Section 2 introduces our cloud microphysics model, capable of simulating cloud formation from the vapor phase via nucleation. Section 3 presents results from simulation case studies exploring different cloud formation processes. Finally, Section 4 discusses potential cloud formation scenarios based on our results and outlines future experimental work needed to better constrain our understanding of cloud formation on Venus.


\section{Model Description} \label{sec:model}
\subsection{Overview\label{subsec:overview}}
To simulate the vertical profiles of cloud particles and condensable vapors on Venus, we use the 1D cloud microphysics model SPECK (Simulator of Particle Evolution, Composition, and Kinetics) \citep{Karyu_2025_EaSpSci}. The model domain extends vertically from 40 to 100 km in altitude with a 1 km resolution. The model incorporates 45 size bins spanning from 1 nm to 30 µm, with the volume of each successive bin doubling. A key feature of SPECK is its moving-center bin scheme \citep{Jacobson_2005_Book}, which treats particle growth in a Lagrangian manner within the size space. This method has been shown to minimize numerical diffusion and yield more accurate predictions of particle size distributions compared to existing Eulerian models for a typical size bin resolution. As demonstrated in \cite{Karyu_2025_EaSpSci}, the model successfully reproduces the cloud structure observed by Large probe Cloud Particle Size Spectrometer (LCPS) on PV \citep{Knollenberg_1980_JGR} when configured with settings from a state-of-the-art microphysics simulation \citep{McGouldrick_2023_PSJ}. In addition, the model has been validated against previous observations by multiple instruments, including Venera probes \citep{Marov_1980_Icarus}, PV LCPS \citep{Knollenberg_1980_JGR}, VEx SPICAV \citep{Luginin_2024_Icarus} in its present form by \citet{Karyu_2026_NatAstron}, using equatorial atmospheric settings. SPECK can handle multiple particle size distributions and their component interactions, making it well-suited to assess the evolution of complex particle compositions. 

The model solves the 1-D equation for cloud component as follows:

\begin{align}\label{eq:continuity}
\frac{\partial c_{q,Ni}(z,t)}{\partial t} ={}& \frac{\partial}{\partial z} \left[ K_{\mathrm{eddy}}(z) n_{\mathrm{air}}(z) \frac{\partial}{\partial z} \left( \frac{c_{q,Ni}(z,t)}{n_{\mathrm{air}}(z)} \right) \right] - \frac{\partial}{\partial z} \left[ w_{\mathrm{sed}}(v_{Ni},z) c_{q,Ni}(z,t) \right]  \nonumber \\
& + \left. \frac{\partial c_{q,Ni}(z,t)}{\partial t} \right|_{\mathrm{cond}} + \left. \frac{\partial c_{q,Ni}(z,t)}{\partial t} \right|_{\mathrm{coag}} + \left. \frac{\partial c_{q,Ni}(z,t)}{\partial t} \right|_{\mathrm{nuc}}
\end{align}

\noindent
where $c_{q,Ni}$ is the concentration (m$^{-3}$) of particle component $q$ in size bin $i$ of distribution $N$ at the altitude $z$ (m) and time $t$ (s), $n_{\mathrm{air}}(z)$ is the air concentration (mol m$^{-3}$), $K_{\mathrm{eddy}}(z)$ is the vertical eddy diffusion coefficient (m$^2$ s$^{-1}$) of air, and $w_{\mathrm{sed}}(v_{Ni},z)$ is the sedimentation velocity (m s$^{-1}$) of aerosol particles with volume $v_{Ni}$ (m$^3$). The first term on the right-hand side of Equation (\ref{eq:continuity}) represents vertical transport by eddy diffusion. The second term accounts for vertical transport due to particle sedimentation. The third term $\left. \frac{\partial c_{q,Ni}}{\partial t} \right|_{\mathrm{cond}}$, the fourth term $\left. \frac{\partial c_{q,Ni}}{\partial t} \right|_{\mathrm{coag}}$, and fifth term $\left. \frac{\partial c_{q,Ni}}{\partial t} \right|_{\mathrm{nuc}}$ are the rates of change (m$^{-3}$ s$^{-1}$) in particle component $q$ in size bin $i$ of distribution $N$ due to condensation, coagulation, and nucleation, respectively. \added{The formulation of these terms are detailed in \citet{Karyu_2025_EaSpSci}}. Molecular diffusion is not included in this study since the model domain is well below the homopause. The sedimentation velocity is expressed as follows \citep{Pruppacher_2010_Book}:

\begin{equation}\label{eq:c3_wsed}
w_{\mathrm{sed}} = \frac{2 r_{v_{Ni}}^2 \rho_{\mathrm{p}} g}{9 \eta} \left[ 1 + \mathrm{Kn}(z) \left\{ A + B \exp\left(-\frac{C}{\mathrm{Kn(z)}}\right) \right\} \right]
\end{equation}

\noindent
where $r_{v_{Ni}}$ is the particle radius (m) corresponding to the volume $v_{Ni}$, $\rho_{\mathrm{p}}$ is the density (kg m$^{-3}$) of the particle, $g=8.7$ m s$^{-2}$ is the gravitational acceleration of Venus, $\eta=1.5 \times 10^{-5}$ kg m$^{-1}$ s$^{-1}$ is the viscosity of CO$_2$ gas, $\mathrm{Kn}(z)$ is the Knudsen number for air, and the constants $A$, $B$, and $C$ are experimental parameters set to be 1.249, 0.42, and 0.87, respectively, following \citet{Kasten_1968_JApplMeteorol}. We assumed that the viscosity of $\text{CO}_2$ is constant across the entire altitude range, although it is strictly temperature-dependent.

The symbol $N$ used in Equation (\ref{eq:continuity}) refers to the type of particle species. For this study, the model, which originally included only H$_2$SO$_4$ and H$_2$O \citep{Karyu_2025_EaSpSci}, has been updated to include gaseous and solid sulfur allotrope (S$_8$). For simplicity, we represent all elemental sulfur produced in the model as S$_8$, as it is expected to be the most stable and abundant sulfur allotrope under Venus’ atmospheric conditions \citep{Krasnopolsky_2007_Icarus, Lyons_2008_JSulfurChem}. Following \citet{Karyu_2026_NatAstron}, meteoric smoke particles (MSPs) from cosmic dust ablation are injected at the model top to supply involatile species for the lower haze. The size of MSP injected at the top boundary is set to 1 nm since it is the typical MSP size observed on Earth \citep{Rapp_2007_AdvSpaceRes}. These particles are assumed to consist of olivine (MgFeSiO$_4$). We set the MSP influx at 10 tons day$^{-1}$, based on cosmic dust ablation modeling for Venus \citep{Carrillo-Sanchez_2020_Icarus}.

\begin{figure*}[h]
\includegraphics[width=\textwidth]{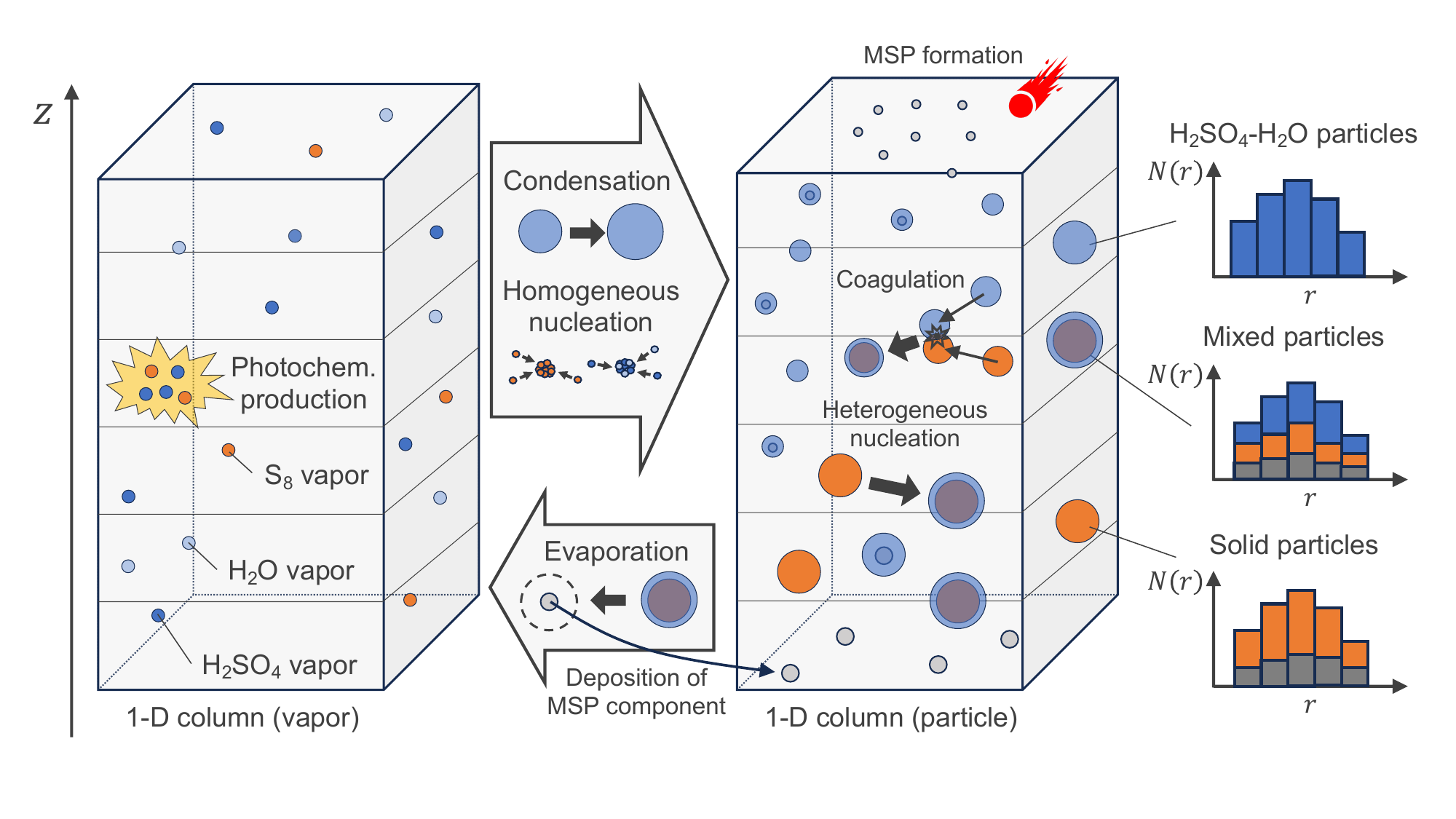}
\caption{Sketch of the model structure and microphysical processes considered in the model.}
\label{fig:model}
\end{figure*}

Figure \ref{fig:model} summarizes the model structure and the implemented microphysical processes. In total, the model includes three gas species (S$_8$, H$_2$SO$_4$, and H$_2$O) and four particle components (olivine, solid S$_8$, liquid H$_2$SO$_4$, and liquid H$_2$O), as detailed in Table \ref{tab:component}. Particles are categorized into three size distributions based on their composition: a CN distribution (type A), an H$_2$SO$_4$-H$_2$O liquid droplet distribution (type B), and a mixed-particle distribution (type AB). The specific components of each distribution are also listed in Table \ref{tab:component}. We do not refer to $\text{H}_2\text{SO}_4$–$\text{H}_2\text{O}$ droplets as nuclei even when they form via homogeneous nucleation. Classifying them as nuclei would blur the distinction between cloud particles and nuclei, given that both share the same primary condensable material.

\begin{deluxetable*}{lcccc}[h]
\label{tab:component}
\tablewidth{0pt}
\tablecaption{Summary of gaseous and particle components included in the model}
\tablehead{
\textbf{Type ($N$)} & \textbf{Substance} & \textbf{   } & \textbf{   } & \textbf{   } \\
\textbf{  } & MgFeSiO$_4$ & S$_8$ & H$_2$SO$_4$ & H$_2$O \\
}
\startdata
Gas                                          & No  & Yes & Yes & Yes     \\
CN particle distribution (A)                 & Yes & Yes & No  & No      \\
H$_2$SO$_4$-H$_2$O droplet distribution (B) & No  & No  & Yes & Yes     \\
Mixed particle distribution (AB)             & Yes & Yes & Yes & Yes     \\
\enddata
\end{deluxetable*}

\subsection{Sulfur allotrope microphysics}\label{subsec:sulfmphys}
We incorporate atmospheric and microphysical processes related to sulfur allotropes, such as photochemical production, condensation, evaporation, and nucleation. Sulfur allotropes are generated through the photolysis of SO$_2$:

\begin{equation}\label{eq:so2_diss}
\text{SO}_2 + h\nu \rightarrow \text{SO} + \text{O}
\end{equation}
\begin{equation}\label{eq:so_diss}
\text{SO} + h\nu \rightarrow \text{S} + \text{O}
\end{equation}

The dissociated oxygen atom reacts with SO$_2$ and forms SO$_3$ which further reacts with H$_2$O to form H$_2$SO$_4$ as follows:

\begin{equation}\label{eq:so3_form}
\text{SO}_2 + \text{O} \rightarrow \text{SO}_3
\end{equation}
\begin{equation}\label{eq:h2so4_form}
\text{SO}_3 + \text{H}_2\text{O} \rightarrow \text{H}_2\text{SO}_4
\end{equation}

Based on the net results of these chemical reactions, \citet{Imamura_2001_JAtmosSci} proposed that the production rates of S and H$_2$SO$_4$ can be expressed using the following stoichiometric relationship:

\begin{equation}\label{eq:sulfchem_all}
3\text{SO}_2 + 2\text{H}_2\text{O} \rightarrow \text{S} + 2\text{H}_2\text{SO}_4
\end{equation}

\begin{figure*}[h]
\centering 
\includegraphics[width=0.4\textwidth]{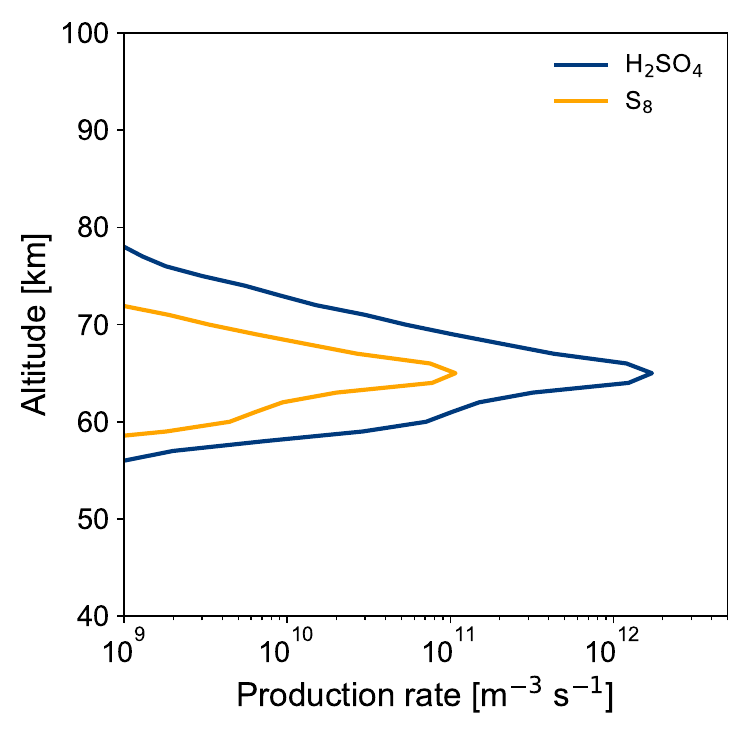}
\caption{Production rates of H$_2$SO$_4$ and S$_8$. The H$_2$SO$_4$ production rate is taken from \citet{Krasnopolsky_2012_Icarus}, and this rate is scaled by $1/16$ for S$_8$ production rate.}
\label{fig:sulfprod}
\end{figure*}

Equation \ref{eq:sulfchem_all} shows that one S atom is produced for every two H$_2$SO$_4$ molecules produced. Because our model does not compute complex sulfur photochemistry, we parameterized the S production rate using the H$_2$SO$_4$ production rate calculated by \citet{Krasnopolsky_2012_Icarus}, following \citet{Karyu_2024_PSJ}. Consequently, the chemical production rate of S$_8$ molecules is set to $1/16$ of the H$_2$SO$_4$ production rate. The molecular mass of S$_8$ is set to 256 amu, calculated as eight times the mass of a single S atom. \added{The production rates of H$_2$SO$_4$ and S$_8$ are shown in Figure \ref{fig:sulfprod}.}

The saturation vapor pressure of S$_8$ is formulated according to \citet{Onischuk_2016_JAerSci} as follows:

\begin{equation}\label{eq:S8sat}
P_{\text{sat,S$\rm_8$}}(T) =
\begin{cases}
1.33 \times 10^{11} \exp\left(-\frac{9484.7}{T}\right), & T > 390 \, \text{K} \\ 
6.60 \times 10^{12} \exp\left(-\frac{11145.1}{T}\right), & T \leq 390 \, \text{K}
\end{cases}
\end{equation}

\noindent
where $P_{\text{sat,S$\rm_8$}}$ is the saturation vapor pressure (Pa), $T$ is the atmospheric temperature (K). The density $\rho_{\text{S$\rm_8$}}$ and surface tension $\sigma_{\text{S$\rm_8$}}$ of S$_8$ are set at 2000 kg m$^{-3}$ \citep{Imamura_2001_JAtmosSci} and 72 mN m$^{-1}$ \citep{Onischuk_2016_JAerSci}, respectively. 

We take the saturation vapor pressure of S$_8$ from \citet{Onischuk_2016_JAerSci} because it yields nucleation rates consistent with experimental measurements. The saturation vapor pressure of S$_8$ used here is valid down to 230 K. In our model, this temperature is reached at approximately 69 km altitude. Since there is no thermodynamic data below this temperature, the expression is extrapolated above this altitude (below 230 K) up to the top of the model domain at 100 km. Furthermore, this profile is nearly identical to the formulation of \citet{Zahnle_2016_ApJ} commonly used in planetary-atmosphere models, across the full model domain. By contrast, the formulation of \citet{Lyons_2008_JSulfurChem} diverges substantially from both of these.

The homogeneous nucleation of S$_8$ is calculated using classical nucleation theory \citep{Pruppacher_2010_Book} as follows:

\begin{equation}\label{eq:homonuc}
J_{\text{hom}} = 4\pi r_{\rm{c}}^2 Z_{\text{homo}} N_{\rm{S_8}} \sqrt{\frac{k_{\rm{B}} T}{\pi m_{\rm{S_8}}}} \exp\left(-\frac{\Delta G_{\text{hom}}}{k_{\rm{B}} T}\right)
\end{equation}
\begin{equation}\label{eq:crad}
r_{\text{c}} = \frac{2 \sigma_{\rm{S_8}} m_{\rm{S_8}}}{\rho_{\rm{S_8}} k_{\rm{B}} T \ln S_{\rm{S_8}}}
\end{equation}
\begin{equation}\label{eq:gibbs}
\Delta G_{\text{hom}} = \frac{4 \pi r_{\rm{c}}^2 \sigma_{\rm{S_8}}}{3}
\end{equation}

\noindent
where, $J_{\text{hom}}$ is the homogeneous nucleation rate (m$^{-3}$ s$^{-1}$), $k_{\text{B}}$ is the Boltzmann constant (J K$^{-1}$), $N_{\text{S}_8}$ is the concentration (m$^{-3}$) of S$_8$ vapor, $m_{\text{S}_8}$ is the molecular mass (kg) of S$_8$ vapor, $S_{\text{S}_8}$ is the saturation ratio of S$_8$ vapor, and $Z_{\text{homo}}$ is the Zeldovich nonequilibrium factor for homogeneous nucleation \citep{Pruppacher_2010_Book}. The nucleated S$_8$ particles are introduced into the smallest size bin of 1 nm in the CN size distribution. 

Heterogeneous nucleation is included to simulate the activation of CN particles into mixed particles coated with liquid H$_2$SO$_4$-H$_2$O. Several approaches exist to calculate the heterogeneous nucleation rate, including the surface diffusion and the direct vapor deposition approaches \citep{Maattanen_2005_JGR}. The former requires parameters that depend strongly on molecular-scale interactions between the condensate and the nucleating surface (e.g., adsorption energy). However, these parameters are not constrained for a system of solid S$_8$ and liquid H$_2$SO$_4$-H$_2$O. Therefore, we incorporate the direct vapor deposition approach \citep{Inada_2002_PhD,Maattanen_2005_JGR}, which does not require these unconstrained parameters. This approach gives the lower limit for the nucleation rate, as the direct vapor deposition approach is slower than the surface diffusion approach \citep{Maattanen_2005_JGR}. 

We note that the heterogeneous nucleation rate is formulated using classical one-component nucleation theory \citep{Maattanen_2005_JGR}, in which the nucleating condensate is treated as pure H$_2$SO$_4$, even though the resulting droplets are in reality a binary H$_2$SO$_4$-H$_2$O solution. A fully self-consistent treatment would instead require two-component heterogeneous nucleation theory, as has been developed for H$_2$O-CO$_2$ heterogeneous nucleation in the Martian atmosphere \citep{Maattanen_2007_JCP}. Extending the present model to a two-component heterogeneous nucleation framework is left for future work. The nucleation rate based on one-component nucleation theory is formulated as follows:

\begin{equation}\label{eq:heteronuc}
J_{\text{het}}(r_{\text{CN}}) = \pi r_{\rm{c}}^2 Z_{\text{het}} N_{\rm{v}} c_{1,{\rm{s}}} \sqrt{\frac{k_{\rm{B}} T}{2\pi m_{\rm{v}}}} \exp\left(-\frac{f(X)\Delta G_{\text{hom}}}{k_{\rm{B}} T}\right)
\end{equation}
\begin{equation}\label{eq:X}
X = \frac{r_{\rm{CN}}}{r_{\rm{c}}}
\end{equation}
\begin{equation}\label{eq:c1}
c_{1,s} = \frac{2r_{\rm{v}}}{v_{\rm{v}}}
\end{equation}

\noindent
where $J_{\text{het}}$ is the heterogeneous nucleation rate (m$^{-2}$ s$^{-1}$), $r_{\text{CN}}$ is the radius (m) of a CN particle, $r_{\text{v}}$ is the radius (m) of the H$_2$SO$_4$ vapor molecule, $v_{\text{v}}$ is the volume (m$^{3}$) of the H$_2$SO$_4$ vapor molecule, $N_{\text{v}}$ is the concentration (m$^{-3}$) of H$_2$SO$_4$ vapor, $m_{\text{v}}$ is the molecular mass (kg) of H$_2$SO$_4$ vapor, $Z_{\text{het}}$ is the Zeldovich nonequilibrium factor for heterogeneous nucleation \citep{Pruppacher_2010_Book}, $m=\cos{\theta}_{\text{c}}$ is the contact parameter that is a function of the contact angle ${\theta}_{\text{c}}$ at which an embryo contacts a substrate at the host particle. The factor $f$ is a function of $m$ and the ratio of the radius of the CN to the critical radius $X$, further described as follows:

\begin{equation}\label{eq:fgeometry}
2f = 1 + \left(\frac{1-mX}{g}\right)^3 + X^3\left[2-3\left(\frac{X-m}{g}\right) + \left(\frac{X-m}{g}\right)^3\right] + 3mX^2\left(\frac{X-m}{g}-1\right)
\end{equation}
\begin{equation}\label{eq:ggeometry}
g = \sqrt{1 + X^2 - 2Xm}
\end{equation}

Since there is no experimental data on the contact angle between solid sulfur (S$_8$) and liquid H$_2$SO$_4$, we set the contact parameter to unity ($m=1$) for simplicity. This treatment also guarantees consistency with previous microphysics modeling efforts, which assumed perfect wetting of CN \citep[e.g.,][]{Imamura_2001_JAtmosSci, Gao_2014_Icarus, McGouldrick_2023_PSJ, Karyu_2024_PSJ}. The heterogeneous nucleation rate is calculated for the entire size range of the CN distribution. Then, the nucleation probability $P(\it{r}_{\rm{CN}})$–the ratio between the number of activated CN ($N_{\rm{act}}$) and the total number of CN ($N_{\rm{tot}}$)–is calculated for each size bin, using the following relationship \citep{lazaridis_1992_JAeroSci, Maattanen_2005_JGR, Tuovinen_2020_JAeroSci}:

\begin{equation}\label{eq:nucprob}
P(r_{\rm{CN}}) = \frac{N_{\text{act}}}{N_{\text{tot}}} = 1 - \exp\left(-J_{\text{het}}(r_{\text{CN}}) r_{\mathrm{CN}}^2 \Delta t\right), 
\end{equation}
\noindent
where $\Delta t$ is the nucleation time (s) set to the model's microphysical time step of 1 s. At each time step, the number of activated CN are calculated using $P(r_{\rm{CN}})$ and transferred from the CN distribution to the mixed droplet distribution. 

The condensation and evaporation rates of S$_8$ are calculated using the Analytical Predictor of Condensation (APC) scheme \citep{Jacobson_2005_Book}, which enables stable calculation of condensation regardless of timestep, as described in \citet{Karyu_2025_EaSpSci}. Strictly speaking, the condensation of S$_8$ can be considered as deposition since the S$_8$ phase transition happens directly from gas to solid  phase at temperatures below 390 K, corresponding to 44 km and above in the Venus atmosphere. On the other hand, ``condensation'' is routinely used to describe the transition of a gas directly into a solid  \citep[e.g.,][]{Lyons_2008_JSulfurChem, Lefevre_2026_JGR}. Therefore, we refer to the phase change of S$_8$ as condensation.

The saturation vapor pressure of S$_8$ predicted by Equation \ref{eq:S8sat} is always lower than that of H$_2$SO$_4$ in the cloud layer. Therefore, S$_8$ condenses onto the lower haze particles supplied from the bottom boundary (see Section \ref{subsec:bcond}) before H$_2$SO$_4$ condenses. Consequently, the composition of CN particles readily leads to a mixture of S$_8$ and lower haze material. For this reason, we include S$_8$ and the lower haze in the same CN distribution. Following \citet{Toon_1982_Icarus}, we assume that CN particles can grow by S$_8$ condensation, whereas S$_8$ does not condense onto particles already coated with liquid H$_2$SO$_4$-H$_2$O. This assumption is consistent with observations suggesting that the upper cloud particles have a spherical surface layer of liquid H$_2$SO$_4$ \citep{Hansen_1974_JAtmosSci, Kawabata_1980_JGR, Markiewicz_2018_Icarus}, implying that S$_8$ condensation onto a liquid surface is ineffective.

\subsection{Homogeneous nucleation of H$_2$SO$_4$-H$_2$O\label{subsec:H$_2$SO$_4$nuc}}
We incorporate the binary homogeneous nucleation of H$_2$SO$_4$-H$_2$O using the parameterization of \citet{Maattanen_2018_JGR}. This parameterization is a significant update from the previous version by \citet{Vehkamaki_2002_JGR}. The previous parameterization developed by \citet{Vehkamaki_2002_JGR} is valid at temperatures between 230.15 K and 305.15 K and relative humidities between 0.01\% and 100\%. Since this parameterization was developed for Earth's atmosphere, the conditions in Venus' atmosphere exceed these ranges. Consequently, \citet{McGouldrick_2017_EPS} reported that this parameterization can only be used at altitudes between $\sim$55 and $\sim$65 km at middle latitudes. On the other hand, the recent parameterization developed by \citet{Maattanen_2018_JGR} is valid at temperatures between 165.15 K and 400.0 K and relative humidities between 0.001\% and 100\%. These parameter ranges fully cover the Venus atmospheric conditions used in the current simulations. The newly formed particles are introduced into the smallest size bin (1 nm) of the H$_2$SO$_4$-H$_2$O droplet distribution, as is the case for the S$_8$ nuclei.

\subsection{Atmospheric conditions\label{subsec:atmoscond}}
\begin{figure*}[h]
\centering 
\includegraphics[width=\textwidth]{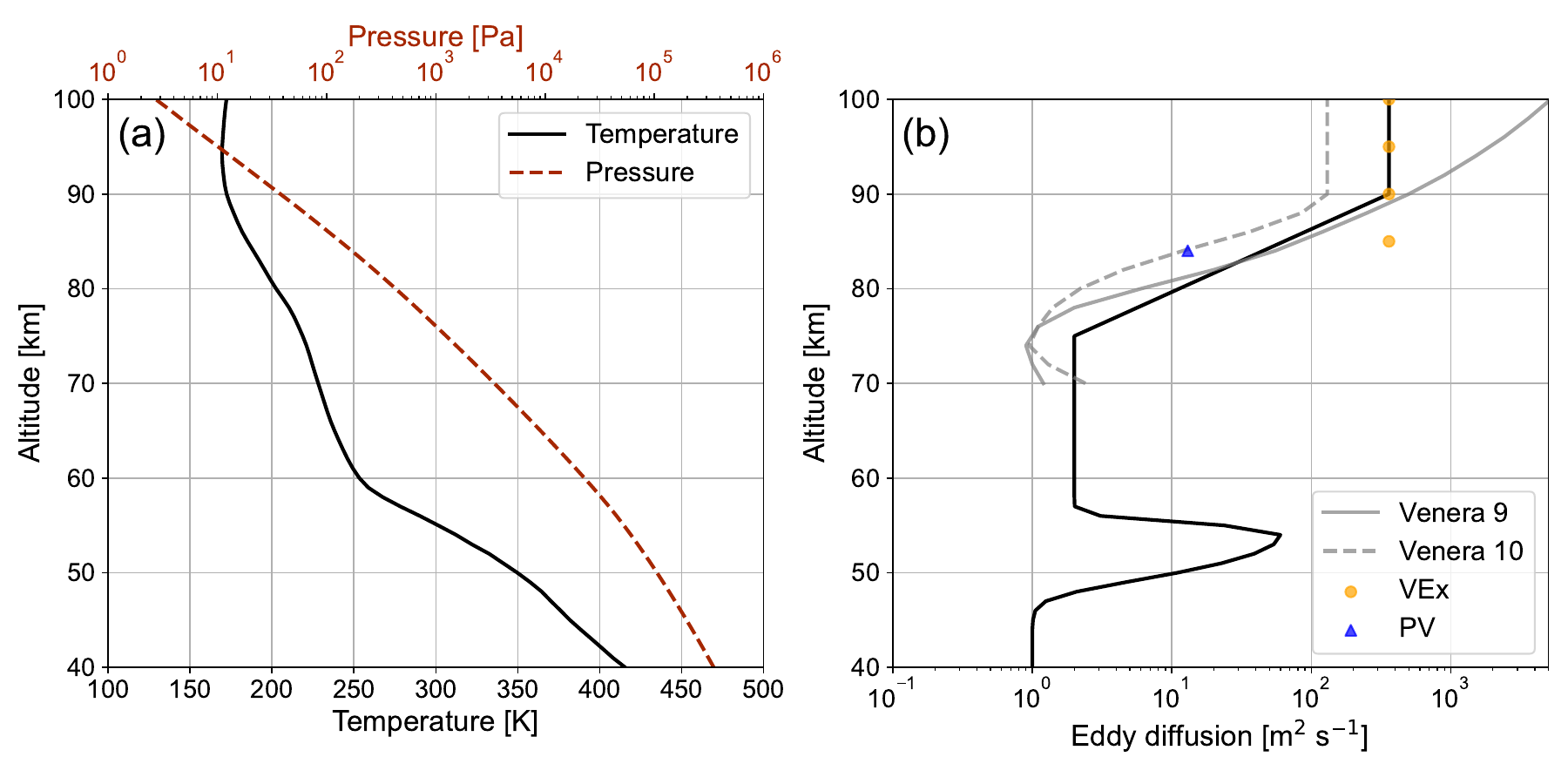}
\caption{(a) Vertical profiles of temperature (black solid line) and pressure (red dashed line) taken from VIRA mid-latitude (45°) profile \citet{Seiff_1985_AdvSpaceRes}. (b) Vertical profile of the eddy diffusion coefficient. Eddy diffusion coefficient estimates taken from Venera 9 and 10 measurements \citep{Krasnopolsky_2019_Book}, VEx \citep{Mahieux_2021_Icarus}, and PV \citep{Lane_1983_Icarus} are also plotted.}
\label{fig:atmoscond}
\end{figure*}

This study focuses on the globally averaged distributions of particles and gas species. The atmospheric pressure and temperature profiles are taken from the mid-latitude (45°) conditions of the Venus International Reference Atmosphere (VIRA) \citep{Seiff_1985_AdvSpaceRes}, as shown in Figure \ref{fig:atmoscond}a. For vertical transport, we follow the approach of \citet{Karyu_2024_PSJ} and represent all transport processes due to atmospheric dynamics using eddy diffusion. The vertical wind is not included in the present study, as introducing vertical wind while satisfying the mass conservation law results in unphysically large vertical wind speed in high altitudes. While we acknowledge the importance of transient vertical wind for reproducing some features, including a tri-modal distribution \citep{Imamura_2001_JAtmosSci}, we focus on the globally averaged cloud structure in this work. 

The complete eddy diffusion profile is shown in Figure \ref{fig:atmoscond}b, which has been used in recent microphysics simulations by SPECK \citep{Karyu_2026_NatAstron}. Following previous studies \citep{James_1997_Icarus, McGouldrick_2023_PSJ, McGouldrick_2007_Icarus}, we use a large eddy diffusion coefficient in the lower and middle cloud layers to account for convective activity. Below the cloud base, the coefficient is set to 1 m$^{2}$ s$^{-1}$. The eddy diffusion is set to 2 m$^{2}$ s$^{-1}$ from 57 km to 75 km, to reproduce the steep H$_2$O VMR gradient \added{as shown in \citet{Karyu_2024_PSJ}}. High eddy diffusion coefficient of 360 m$^{2}$ s$^{-1}$ is adapted above 90 km based on \citet{Mahieux_2021_Icarus}. Between 75 and 90 km, the eddy diffusion is interpolated linearly in logarithmic scale. Compared to \citet{Karyu_2024_PSJ}, the eddy diffusion profile in the upper haze layer is shifted upward by 5 km, as this adjustment yields better consistency with multi-probe limb measurements from VEx \citep{Mahieux_2021_Icarus}, Venera 9 and 10 \citep{Krasnopolsky_2019_Book}, and PV \citep{Lane_1983_Icarus}. Accordingly, this eddy diffusion profile quantitatively reproduces the observed haze extinction \citep{Karyu_2026_NatAstron}. Furthermore, this profile is broadly consistent with recent 3-D large-eddy simulations \citep{Lefevre_2022_Icarus, Lefevre_2024_GRL}, which predict highly variable eddy diffusion coefficients centered around $\sim$1 m$^{2}$s$^{-1}$, $\sim$100 m$^{2}$s$^{-1}$, and $\sim$1 m$^{2}$s$^{-1}$at altitudes of $<$45 km, 45–55 km, and $>$55 km, respectively.


\subsection{Boundary conditions\label{subsec:bcond}}
The lower boundary condition for gas species is a fixed volume mixing ratio (VMR) at 40 km. The VMR of H$_2$SO$_4$ in the sub-cloud region has been reported to be approximately 4 ppm \citep{Imamura_2017_EPS, Kolodner_1998_Icarus, Oschlisniok_2021_Icarus}, while that of H$_2$O is reported to be $\sim$30 ppm at altitudes of 30–40 km \citep{Arney_2014_JGRPlanets, Bezard_2011_Icarus, Chamberlain_2013_Icarus, Fedorova_2015_PSS, Marcq_2008_JGR}. Based on these observations, the lower boundary VMRs for H$_2$SO$_4$ and H$_2$O are set to 4 ppm and 30 ppm, respectively.

To date, there have been no direct measurements of sulfur allotropes in the cloud layer. However, \citet{Krasnopolsky_2007_Icarus} predicts that $\sim$30 ppm of sulfur allotropes are present at 40 km as a result of lower atmospheric thermochemistry. Assuming that these allotropes exist mainly as S$_8$ \citep{Lyons_2008_JSulfurChem}, the lower boundary VMR for S$_8$ is set to 3.75 ppm, which is stoichiometrically 1/8 of the total sulfur atom mixing ratio.
For particles, the lower boundary condition is a zero gradient of mixing ratio. Thus, particles existing at the lower boundary fall out of the model domain at the sedimentation speed. The upper boundary is a zero-flux condition for all species—both gases and particles.

\subsection{Case studies\label{subsec:cases}}
To investigate the contribution of each type of nuclei to cloud formation, we designed several case studies, each incorporating a different set of microphysical processes or particle components. The nominal case includes all processes and components described above and serves as a benchmark for this study. We then performed a series of sensitivity simulations, systematically excluding key processes—such as H$_2$SO$_4$ homogeneous nucleation, S$_8$ vapor formation, and MSP influx—to isolate the effect of each source of nuclei on the resulting cloud structure. These experimental settings are summarized in Table \ref{tab:cases}. For each case, we performed a simulation for $1.5\times10^{10}$ s. We assess the convergence of the model simulation based on the ratio of incoming MSP flux at the model top to outgoing MSP flux from the bottom because this balance takes the longest time to reach the steady state. The simulation length adopted here is long enough for the model to reach this MSP flux ratio to be unity, as presented in \citep{Karyu_2026_NatAstron}. We present the steady-state results in the next section. 

\begin{deluxetable*}{lccc}[h]
\label{tab:cases}
\tablewidth{0pt}
\tablecaption{List of case studies}
\tablehead{
\textbf{Simulation name} & \textbf{H$_2$SO$_4$ homo. nuc.} & \textbf{S$_8$ vapor} & \textbf{MSP influx}}
\startdata
Nominal & Yes & Yes & Yes \\
No H$_2$SO$_4$ homo. nuc. & No & Yes & Yes \\
No S$_8$ vapor & Yes & No & Yes \\
No MSP influx & Yes & Yes & No \\
\enddata
\end{deluxetable*}

\section{Results}\label{sec:results}

\subsection{Nominal case\label{subsec:resnom}}

\subsubsection{Vapor and condensed species}\label{subsubsec:vapor_cond}

\begin{figure*}[h]
  \centering
  \includegraphics[width=\textwidth]{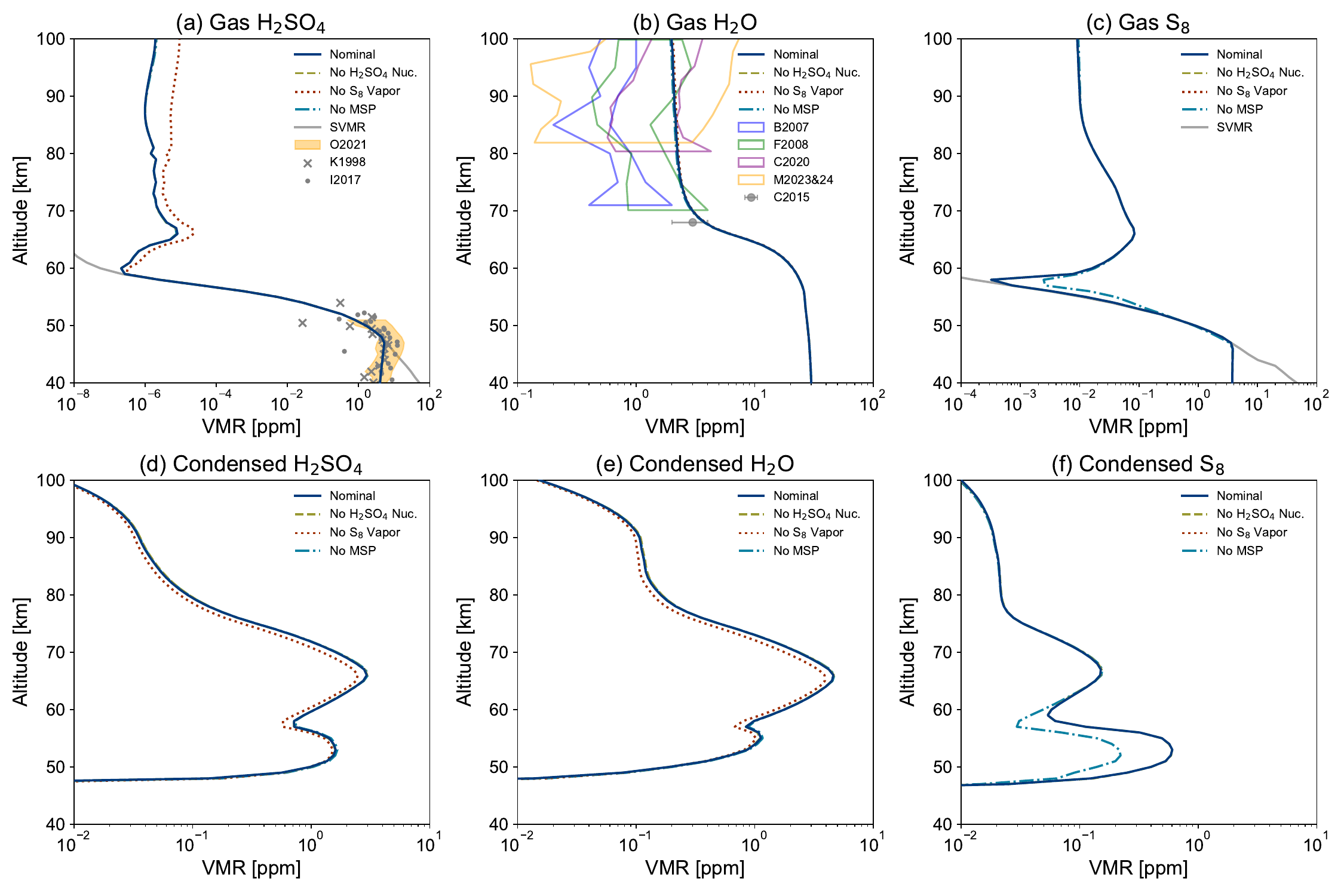}
  \caption{Simulated vertical profiles of (a) H$_2$SO$_4$ vapor VMR, (b) H$_2$O vapor VMR, and (c) S$_8$ vapor VMR, (d) condensed H$_2$SO$_4$ VMR, (e) condensed H$_2$O VMR, and (f) condensed S$_8$ VMR in each case, plotted with observed values. H$_2$SO$_4$ vapor measurements are taken from \citet{Oschlisniok_2021_Icarus} (O2021), \citet{Kolodner_1998_Icarus} (K1998), and \citet{Imamura_2017_EPS} (I2017). H$_2$O measurements are taken from \citet{Bertaux_2007_Nat} (B2007), \citet{Fedorova_2008_JGRPlanets} (F2008), \citet{Chamberlain_2020_Icarus} (C2020), \citet{Mahieux_2023_Icarus_TempCO2H2O}, \citet{Mahieux_2024_PNAS} (M2023\&24), and \citet{Cottini_2015_PSS} (C2015). Saturation Vapor Mixing Ratio (SVMR) is also plotted with a gray line for H$_2$SO$_4$ and S$_8$. Note that the nominal results are nearly identical to those obtained without H$_2$SO$_4$-H$_2$O homogeneous nucleation.}
  \label{fig:vapor}
\end{figure*}

The simulated H$_2$SO$_4$ VMR profile is consistent with previous observations below 60 km \citep{Kolodner_1998_Icarus, Imamura_2017_EPS, Oschlisniok_2021_Icarus} (Figure \ref{fig:vapor}a). The profile closely follows the saturation VMR from 48 to 60 km, where the photochemical production of H$_2$SO$_4$ is negligible. Above 60 km, the H$_2$SO$_4$ vapor is supersaturated, which is consistent with recent cloud modeling studies incorporating the same H$_2$SO$_4$ production profile \citep{Dai_2022_JGRPlanets, Karyu_2024_PSJ, Shao_2024_JGRPlanets}.


The H$_2$O VMR profile is in good agreement with the VEx observations \citep{Chamberlain_2020_Icarus, Cottini_2015_PSS, Fedorova_2008_JGRPlanets, Mahieux_2023_Icarus_TempCO2H2O, Mahieux_2024_PNAS} (Figure \ref{fig:vapor}b), while it slightly exceeds the observed values. The rapid decrease in H$_2$O VMR between 60 and 70 km is caused by a combination of chemical loss via reaction with SO$_3$ and the downward flux of liquid H$_2$O driven by droplet sedimentation \citep{Karyu_2024_PSJ}.

The S$_8$ VMR profile is subsaturated below 48 km, closely follows the saturation curve from 48 to 59 km, and becomes supersaturated above 59 km (Figure \ref{fig:vapor}c). Its peak VMR of $\sim$100 ppb is located at an altitude of approximately 67 km. The cloud base for both H$_2$SO$_4$ and S$_8$ is located at 48 km, as both vapors are undersaturated below this altitude. These characteristics of the cloud base are consistent with the findings of \citet{Krasnopolsky_2016_Icarus}, who studied S$_8$ condensation using a simplified model.

The VMRs of condensed species exhibit two distinct peaks around 54 km and 67 km (Figure \ref{fig:vapor}d–f). The peak at 54 km reaches approximately 2 ppm for $\text{H}_2\text{SO}_4$, 1 ppm for $\text{H}_2\text{O}$, and 0.6 ppm for $\text{S}_8$. The formation of this peak is driven by enhanced condensation from convective eddy diffusion (Figure \ref{fig:atmoscond}b). The peak at 67 km reaches approximately 3 ppm for $\text{H}_2\text{SO}_4$, 4 ppm for $\text{H}_2\text{O}$, and 0.1 ppm for $\text{S}_8$, resulting from the photochemical production of $\text{H}_2\text{SO}_4$ and $\text{S}_8$ \added{(Figure \ref{fig:sulfprod})}. Although $\text{H}_2\text{O}$ is not photochemically produced at this altitude, its strong binding affinity with $\text{H}_2\text{SO}_4$ promotes co-condensation, generating the $\text{H}_2\text{O}$ peak as well. The VMRs of the condensed species monotonically decrease above 67 km, as the cloud becomes thinner with increasing altitude. Below 48 km, high temperatures make all condensable species evaporate, resulting in their rapid decrease with decreasing altitude.

\subsubsection{Size distribution, nucleation rate, and microphysical timescales}\label{subsubsec:sizedist}

\begin{figure*}[h]
\centering 
\includegraphics[width=0.8\textwidth]{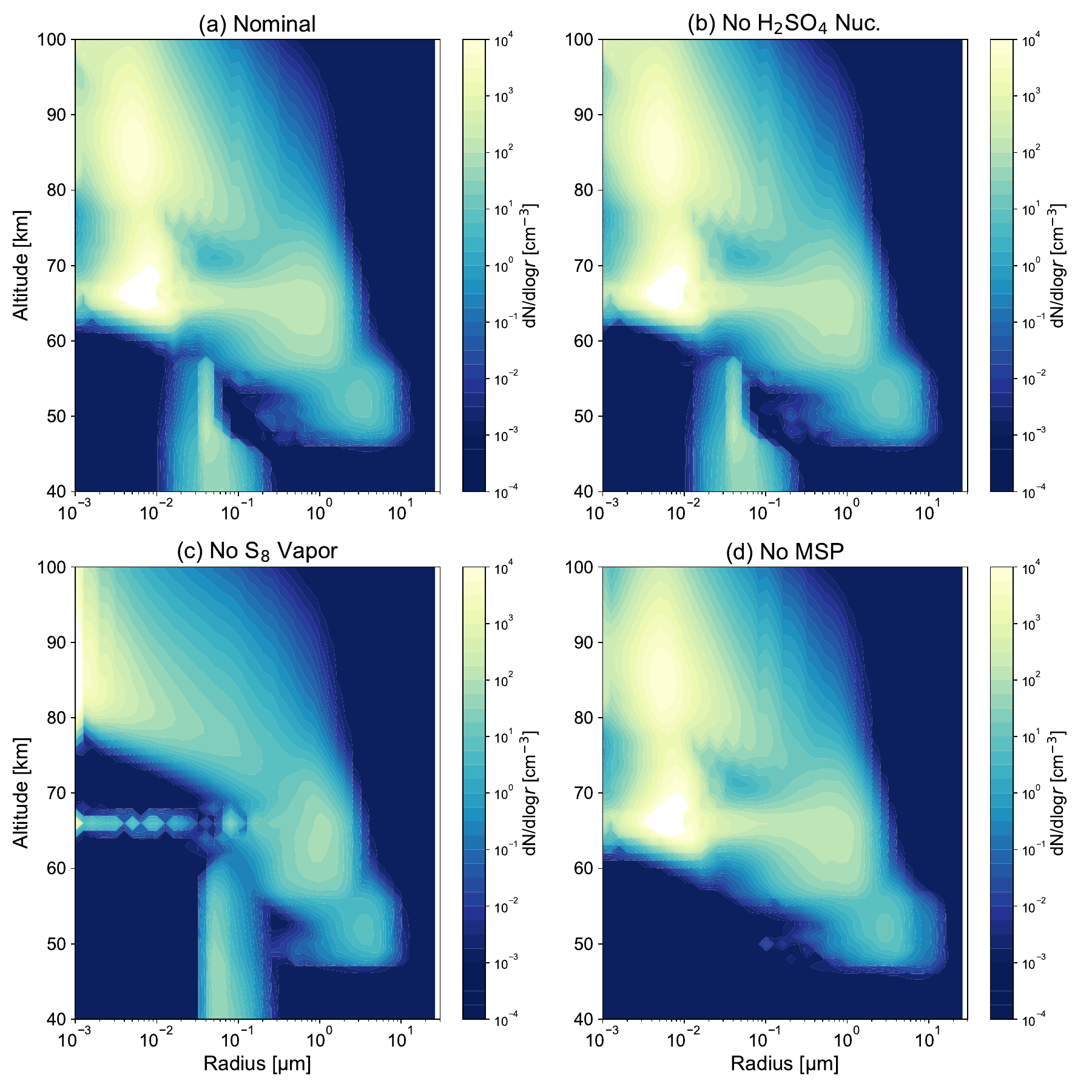}
\caption{Simulated particle size distribution as a function of particle radius and altitude simulated in (a) Nominal, (b) No H$_2$SO$_4$-H$_2$O homogeneous nucleation, (c) No S$_8$ vapor, and (d) No MSP influx cases. The discontinuous size distribution below 0.1 µm between 60 and 70 km is an artifact due to the condensation scheme treated in a Lagrangian manner \citep[see,][]{Karyu_2025_EaSpSci}.}
\label{fig:sizedist2D}
\end{figure*}

\begin{figure*}[h]
\centering 
\includegraphics[width=0.7\textwidth]{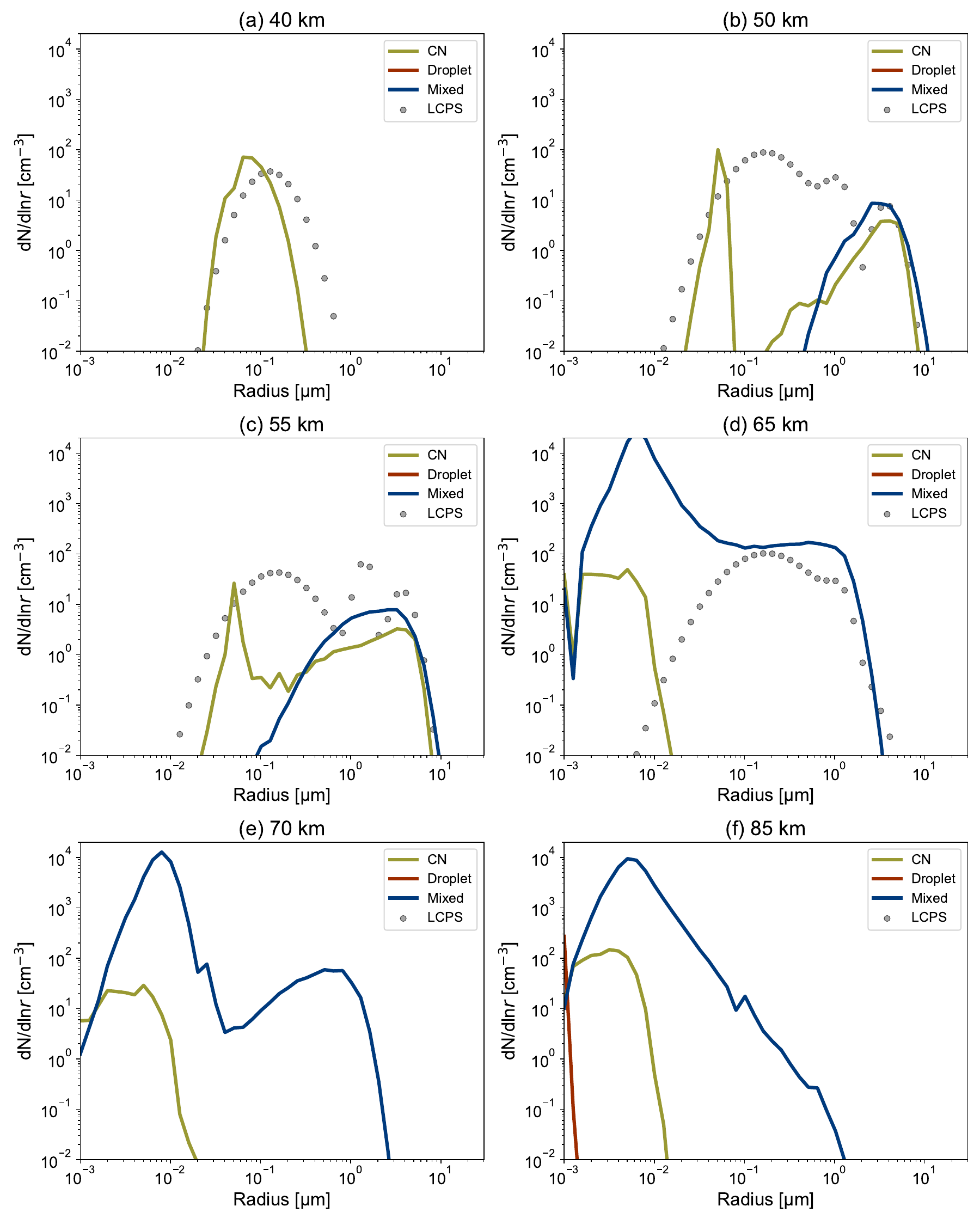}
\caption{Simulated size distribution of the CN particles (yellow), H$_2$SO$_4$-H$_2$O droplets (red), and mixed particles (blue) at altitudes of (a) 40 km, (b) 50 km, (c) 55 km, (d) 65 km, (e) 70 km, (f) 85 km in Nominal case. The simulated distributions are compared with the LCPS in-situ measurements by \citet{Knollenberg_1980_JGR} (gray circles). The red line is rarely seen in the plot because the H$_2$SO$_4$-H$_2$O homogeneous nucleation only occurs at high altitudes.}
\label{fig:nomsizedist}
\end{figure*}

The nominal case reproduces the typical Venus cloud structure, which consists of different particle size modes at various altitudes (Figures \ref{fig:sizedist2D}a and \ref{fig:nomsizedist}). At 40 km, the simulated size distribution exhibits a lognormal distribution with a peak number density of 60 cm$^{-3}$ (Figure \ref{fig:nomsizedist}a). This distribution agrees well with the LCPS results \citep{Knollenberg_1980_JGR} \added{and replicates recent simulations by SPECK \citep{Karyu_2026_NatAstron}, which showed that these submicron particles originate from MSP accumulation. The peak radius is slightly underestimated. In our model, MSPs and their coagulation products are assumed to be compact spheres. However, the coagulation of solid particles may form fractal aggregates, which have larger collision cross-sections and lower sedimentation velocities than compact spheres of the same mass, as noted in \citet{Karyu_2026_NatAstron}. Both effects would promote growth toward larger sizes, suggesting that the spherical assumption may lead to an underestimation of coagulation growth and could explain the simulated size distribution slightly shifted to smaller sizes.} 

At 50 km, the size distribution consists of submicron CN particles and mixed-phase droplets (Figure \ref{fig:nomsizedist}b). The droplets reach a peak number density of 10 cm$^{-3}$ near 3 µm, corresponding to the Mode 3 particles observed by the LCPS. The model does not produce 1-µm particles because they evaporate rapidly under steady-state conditions at this altitude. Previous Venus microphysics models report the same trend \citep[e.g.,][]{Imamura_2001_JAtmosSci, McGouldrick_2023_PSJ}. Specifically, \citet{Imamura_2001_JAtmosSci} demonstrated that producing Mode 2 particles requires transient vertical mixing to create supersaturated conditions and prevent evaporation. Similarly, \citet{McGouldrick_2023_PSJ} argued that the absence of Mode 2 particles at 50 km stems from omitting such dynamical processes that perturb steady-state conditions. At 55 km, the size distribution resembles that at 50 km, but contains 1-µm particles in addition to 3-µm particles (Figure \ref{fig:nomsizedist}c). This profile is roughly consistent with LCPS observations \citep{Knollenberg_1980_JGR} and recent microphysics modeling \citep{McGouldrick_2023_PSJ, Karyu_2025_EaSpSci}. \added{At both 50 and 55 km altitudes, the submicron CN form a narrow peak near 0.05 µm and their number density decreases by more than an order of magnitude above $\sim$0.1 µm. Thus, only part of the observed Mode 1 is reproduced, and the distribution is narrower than the LCPS observations. This is because the larger CN overcome the Kelvin barrier for S$_8$ condensation and are removed from the Mode 1 size range.}

The size distribution at 65 km consists of 0.01-µm particles with a peak density exceeding 10$^{4}$ cm$^{-3}$ and a flat profile between 0.1 µm and 1 µm with an approximate number density of 100 cm$^{-3}$ (Figure \ref{fig:nomsizedist}d). CN particles are also present below 0.01 µm with a number density of 40 cm$^{-3}$. The model overestimates the Mode 2 number density compared to LCPS observations \citep{Knollenberg_1980_JGR}, producing a flat distribution across 0.1 to 1 µm rather than clearly separated Mode 1 and Mode 2 peaks. A recent microphysical study \citep{McGouldrick_2023_PSJ} identified the same trend at 65 km, attributing this flat feature to several possibilities, such as transport unresolved by a 1-D model, microphysical parameters such as the CN contact angle, or numerical diffusion during condensational growth. However, SPECK uses a moving-center scheme that is less susceptible to numerical diffusion \citep{Karyu_2025_EaSpSci}. Thus, it is likely that either transport effects or unconstrained microphysical parameters drive this feature. In particular, the latter one is poorly constrained, as discussed in Section \ref{subsec:perspective}.

\begin{figure*}[h]
\centering
\includegraphics[width=\textwidth]{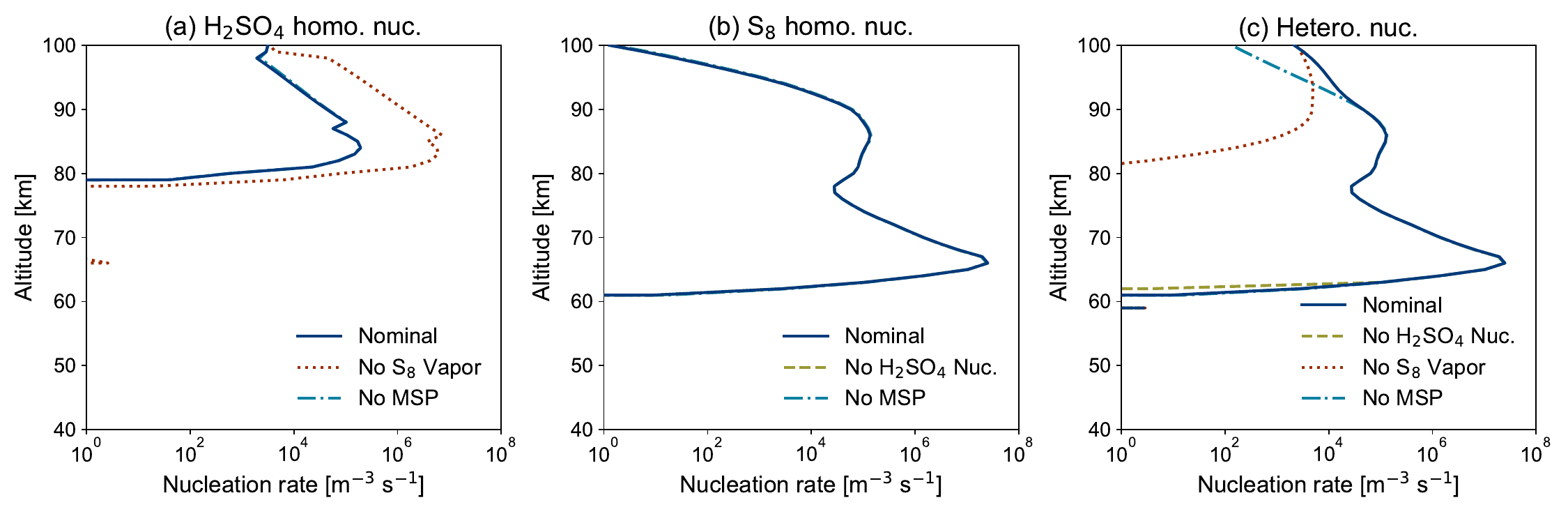}
\caption{Simulated vertical profiles of (a) H$_2$SO$_4$-H$_2$O homogeneous nucleation rate, (b) S$_8$ homogeneous nucleation rate, and (c) heterogeneous nucleation rate of H$_2$SO$_4$-H$_2$O onto the solid aerosols composed of S$_8$ and MSP in each case. Note that the H$_2$SO$_4$ homogeneous nucleation rate is not shown for the case study without H$_2$SO$_4$-H$_2$O homogeneous nucleation, and that the S$_8$ homogeneous nucleation rate is not shown for the case study without S$_8$ vapor. Note that the nominal results are nearly identical to those obtained without H$_2$SO$_4$-H$_2$O homogeneous nucleation in panels (b) and (c).}
\label{fig:nucrate}
\end{figure*}

At 70 km, the size distribution exhibits two distinct peaks near 0.01 and 1 µm, with number densities of 10$^{4}$ and 100 cm$^{-3}$, respectively (Figure \ref{fig:nomsizedist}e). The population mainly consists of mixed particles, though CN particles are also present below 0.01 µm with a number density of 20 cm$^{-3}$. In contrast, the size distribution at 85 km features a single peak near 0.01 µm and decreases monotonically toward larger radii (Figure \ref{fig:nomsizedist}f). Mixed particles remain the primary component, alongside CN particles below 0.01 µm at a number density of roughly 100 cm$^{-3}$. Because homogeneous $\text{H}_2\text{SO}_4$–$\text{H}_2\text{O}$ nucleation can happen in this altitude range (Figure \ref{fig:nucrate}a), pure $\text{H}_2\text{SO}_4$–$\text{H}_2\text{O}$ droplets appear at 1 nm.

The new particle formation via homogeneous nucleation occurs above 60 km (Figure \ref{fig:nucrate}a). The H$_2$SO$_4$-H$_2$O homogeneous nucleation rate peaks at approximately 85 km. This is a combined result of H$_2$SO$_4$ supersaturation due to photochemical production (Figure \ref{fig:vapor}) and lower temperatures in the mesosphere (Figure \ref{fig:atmoscond}). The S$_8$ homogeneous nucleation rate is $\sim1\times10^7$ m$^{-3}$ s$^{-1}$ and peaks around 67 km (Figure \ref{fig:nucrate}b), overlapping with its photochemical production rate profile. Since this rate is orders of magnitude larger than that of H$_2$SO$_4$-H$_2$O, the S$_8$ homogeneous nucleation is considered as the primary particle generation mechanism. The heterogeneous nucleation rate of H$_2$SO$_4$-H$_2$O onto S$_8$ particles shows a nearly identical profile to the S$_8$ homogeneous nucleation rate (Figure \ref{fig:nucrate}c). This indicates that nearly all generated particles are converted into cloud droplets before the number density is reduced by coagulation.




\begin{figure*}[h]
\centering 
\includegraphics[width=0.8\textwidth]{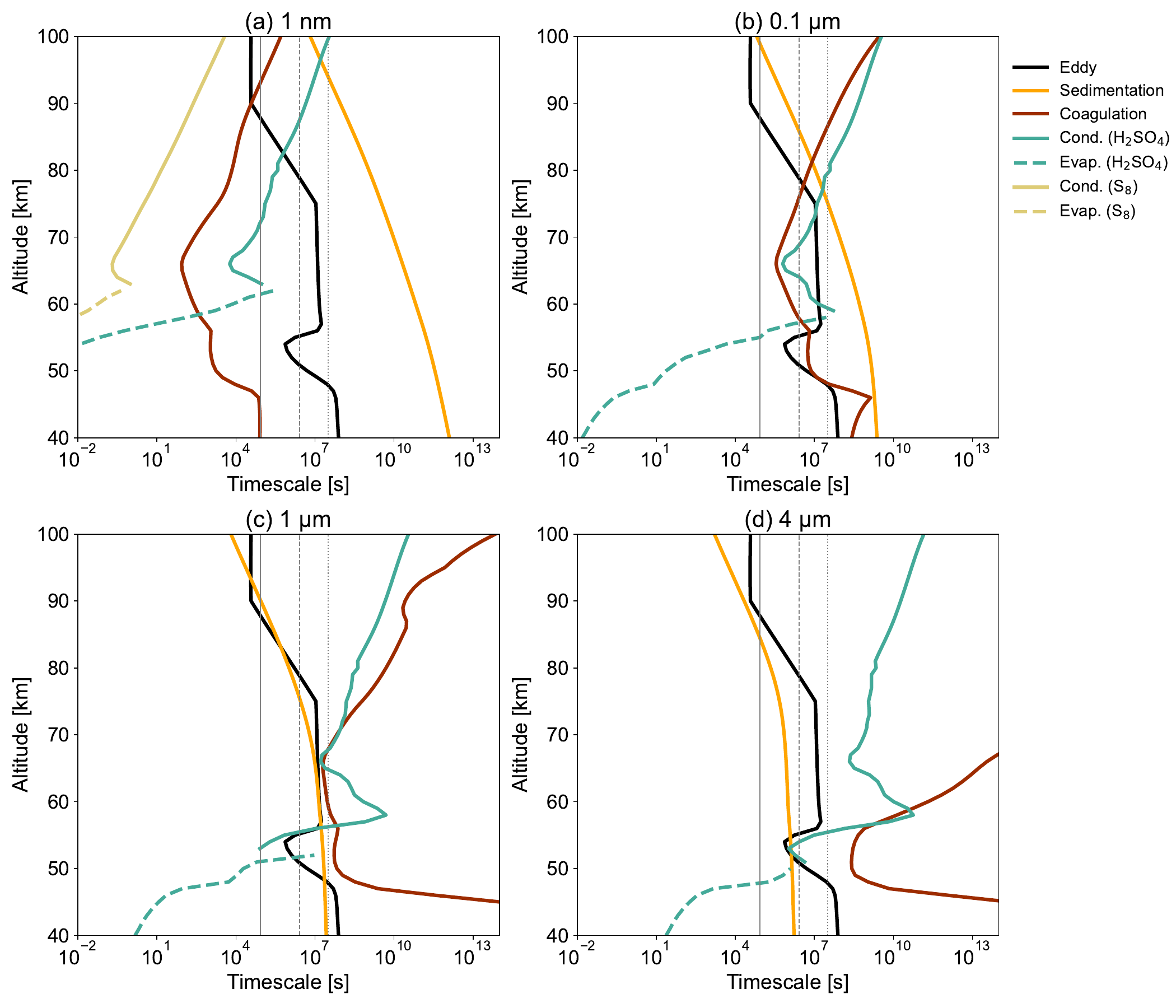}
\caption{Timescale of microphysical processes in the nominal model. The selected radius of 1 nm, 0.1 µm, 1 µm, and 4 µm corresponds to the size of nuclei, Mode 1, Mode 2, and Mode 3 particles. The vertical gray lines indicate reference timescales set at 1 Earth day (solid), 1 month (dashed), and 1 Earth year (dotted).}
\label{fig:timescale}
\end{figure*}

To evaluate the hierarchy of modeled microphysical processes, we calculated the timescales for eddy diffusion, sedimentation, coagulation, and condensation across various particle radii and altitudes (Figure \ref{fig:timescale}). The derivations of each timescale are described in Appendix \ref{ap:timescale}. Because physical processes with shorter timescales dominate, identifying the governing mechanism at any given altitude simply requires finding the phenomenon with the shortest timescale.

Particle production in our model is dominated by the homogeneous nucleation of $\text{S}_8$ near 67 km (Figure \ref{fig:nucrate}b). These $\text{S}_8$ particles undergo rapid condensational growth, as $\text{S}_8$ condensation operates on the shortest timescale at this altitude (Figure \ref{fig:timescale}a). This growth is reflected in the size distributions in Figures \ref{fig:nomsizedist}d and \ref{fig:nomsizedist}e, where the CN distribution extends from 1 nm to 0.01 µm. These S$_8$ particles are then activated via heterogeneous nucleation and transferred to the mixed-particle size distribution, creating a peak in their number density at approximately 0.01 µm. 
Homogeneous $\text{H}_2\text{SO}_4$–$\text{H}_2\text{O}$ nucleation also occurs above 80 km. However, it does not contribute to net particle generation because $\text{H}_2\text{SO}_4$–$\text{H}_2\text{O}$ droplets are scavenged by other particles prior to condensational growth, as the H$_2$SO$_4$ condensation timescale is longer than that of coagulation. For $\text{H}_2\text{SO}_4$–$\text{H}_2\text{O}$ droplets, coagulation represents the fastest microphysical processes above 80 km, given that S$_8$ cannot condense on $\text{H}_2\text{SO}_4$–$\text{H}_2\text{O}$ droplets in this model.

Mode 1 submicron particles are present across all altitudes, but the governing processes vary depending on height (Figure \ref{fig:timescale}b). Below 57 km and above 77 km, eddy diffusion operates on the shortest timescale. Above 77 km, sedimentation is the second most dominant process, whereas microphysical processes such as coagulation and condensation act on much longer timescales. This shows that the vertical distribution of Mode 1 particles in the upper haze layer is primarily governed by an equilibrium between eddy diffusion and sedimentation. Below 57 km, coagulation is the second most dominant process. Thus, particles basically remain in eddy diffusion equilibrium alongside coagulation growth. In the upper cloud region between 57 and 77 km, microphysical processes overtake transport mechanisms. Coagulation dominates in this region, followed by $\text{H}_2\text{SO}_4$ condensation. Consequently, Mode 1 particles in the upper cloud region undergo growth on timescales of a few days to one month.

Above about 70 km, the vertical distribution of 1-µm (Mode 2) particles is determined by an equilibrium between eddy diffusion and sedimentation (Figure \ref{fig:timescale}c), as these two processes have the shortest and competing timescales. Near 67 km in the upper cloud region, four processes operate on nearly identical timescales, including eddy diffusion, sedimentation, coagulation, and $\text{H}_2\text{SO}_4$ condensation. This indicates that Mode 2 particles are transported by eddy diffusion or sedimentation as soon as they reach a size of 1 µm. Therefore, the maximum size of upper cloud particles is determined by a balance between transport and microphysics. The outcome of this competition appears in Figure \ref{fig:nomsizedist}d, where particle number density drops sharply above 1 µm. Between 57 and 67 km, eddy diffusion and sedimentation dominate, transporting particles downward. As soon as particles descend past 57 km, the governing processes change. Convective mixing is established below this altitude, constantly replenishing $\text{H}_2\text{SO}_4$ vapor. This replenishment shortens the condensation timescale for Mode 2 particles, allowing them to grow between 52 and 57 km. This transition is shown in Figure \ref{fig:sizedist2D}a, where Mode 2 particles begin growing as they descend from the upper cloud to the middle cloud region. Below 52 km, particles evaporate because $\text{H}_2\text{SO}_4$ is subsaturated for 1-µm particles due to the Kelvin effect. Because the evaporation timescale is shorter than the transport timescale, particles undergo complete evaporation before being transported farther downward. This explains why Mode 2 particles are absent at 50 km in this model (Figure \ref{fig:nomsizedist}b).

Mode 3 (4-µm) particles are present only between 48 and 57 km, where eddy diffusion, sedimentation, and $\text{H}_2\text{SO}_4$ condensation compete on comparable timescales (Figure \ref{fig:timescale}d), analogous to the behavior of 1-µm particles in the upper cloud region. Consequently, Mode 3 particles are transported away by eddy diffusion or sedimentation as soon as they reach 4 µm in size. This competition is evident in Figures \ref{fig:nomsizedist}b and \ref{fig:nomsizedist}c, where the particle number density drops sharply above 4 µm.

%

\subsubsection{Comparison with observed cloud properties}\label{subsubsec:micro_prop}

\begin{figure*}[h]
\centering 
\includegraphics[width=\textwidth]{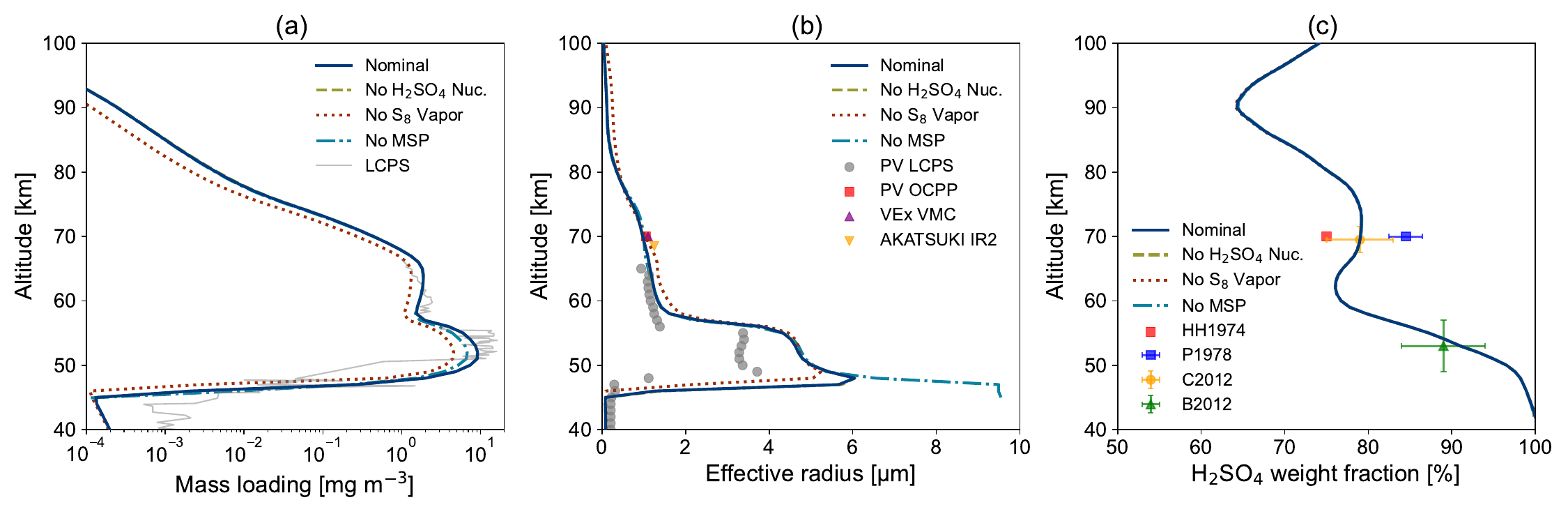}
\caption{Simulated vertical profiles of (a) mass loading, (b) effective radius, (c) H$_2$SO$_4$ weight fraction in each case, plotted with observed values. The mass loading observation is taken from the PV LCPS measurements \citep{Knollenberg_1980_JGR}. The effective radius ($r_{\rm{eff}}$) is calculated from the size distribution using reported size distribution by \citet{Knollenberg_1980_JGR} and formula $r_{\rm{eff}} = \int r^3 n(r) dr / \int r^2 n(r) dr$. The effective radius observations are also taken from PV OCPP \citep{Kawabata_1980_JGR}, VEx VMC \citep{Markiewicz_2018_Icarus}, and AKATSUKI IR2 \citep{Sato_2020_Icarus}. The measurements of H$_2$SO$_4$ weight fraction is taken by \citet{Hansen_1974_JAtmosSci} (HH1974), \citet{Pollack_1978_Icarus} (P1978), \citet{Cottini_2012_Icarus} (C2012), and \citet{Barstow_2012_Icarus} (B2012). Note that the nominal results are nearly identical to those obtained without H$_2$SO$_4$-H$_2$O homogeneous nucleation.}
\label{fig:mload_reff}
\end{figure*}

The simulated mass loading is consistent with the PV LCPS observations (Figure \ref{fig:mload_reff}a). The first mass loading peak, centered at approximately 52 km, is formed by condensation of H$_2$SO$_4$ vapor supplied from the sub-cloud region. The second peak, around 65 km, results from S$_8$ homogeneous nucleation (Figure \ref{fig:nucrate}b) and subsequent particle growth via H$_2$SO$_4$ condensation; this process is a direct consequence of photochemistry in the upper cloud layer, as indicated in Figure \ref{fig:sulfprod}. This result also aligns with the condensed-phase VMR profiles (Figure \ref{fig:vapor}d-f). This overall cloud formation mechanism is consistent with previous microphysics simulations \citep{Imamura_2001_JAtmosSci, James_1997_Icarus, McGouldrick_2007_Icarus, Gao_2014_Icarus, McGouldrick_2023_PSJ, Karyu_2024_PSJ}.

We derived the effective radius for comparison with remote sensing observations, defined as the area-weighted mean particle radius (Figure \ref{fig:mload_reff}b). The simulated profile is consistent with the in-situ data from PV LCPS \citep{Knollenberg_1980_JGR} in the upper cloud layer, showing an effective radius of $\sim$1 µm. Furthermore, the simulated effective radius of $\sim$1 µm at the cloud-top altitude ($\sim$70 km) agrees with previous remote sensing measurements \citep{Kawabata_1980_JGR, Markiewicz_2018_Icarus, Satoh_2021_Icarus}. 

The weight fraction of $\text{H}_2\text{SO}_4$ in the droplets was calculated for comparison with previous observations (Figure \ref{fig:mload_reff}c). At 70 km, the weight fraction is approximately 79\%, which is consistent with 75-83\% reported by VEx/VIRTIS measurements \citep{Cottini_2012_Icarus} and the value range reported by previous ground-based measurements between 75\% \citep{Hansen_1974_JAtmosSci} and 85\% \citep{Pollack_1978_Icarus}. Within the main cloud deck, the calculated weight fraction agrees well with the reported value of $\sim$90\% by \citet{Barstow_2012_Icarus}. \added{The weight fraction is nearly identical among all case studies. This is expected because the H$_2$SO$_4$ weight fraction of the droplets is practically determined by temperature and H$_2$O partial pressure. The temperature profile is common to all cases, and the H$_2$O VMR is nearly the same among the cases (Figure \ref{fig:vapor}b).}

\begin{figure*}[h]
\centering 
\includegraphics[width=\textwidth]{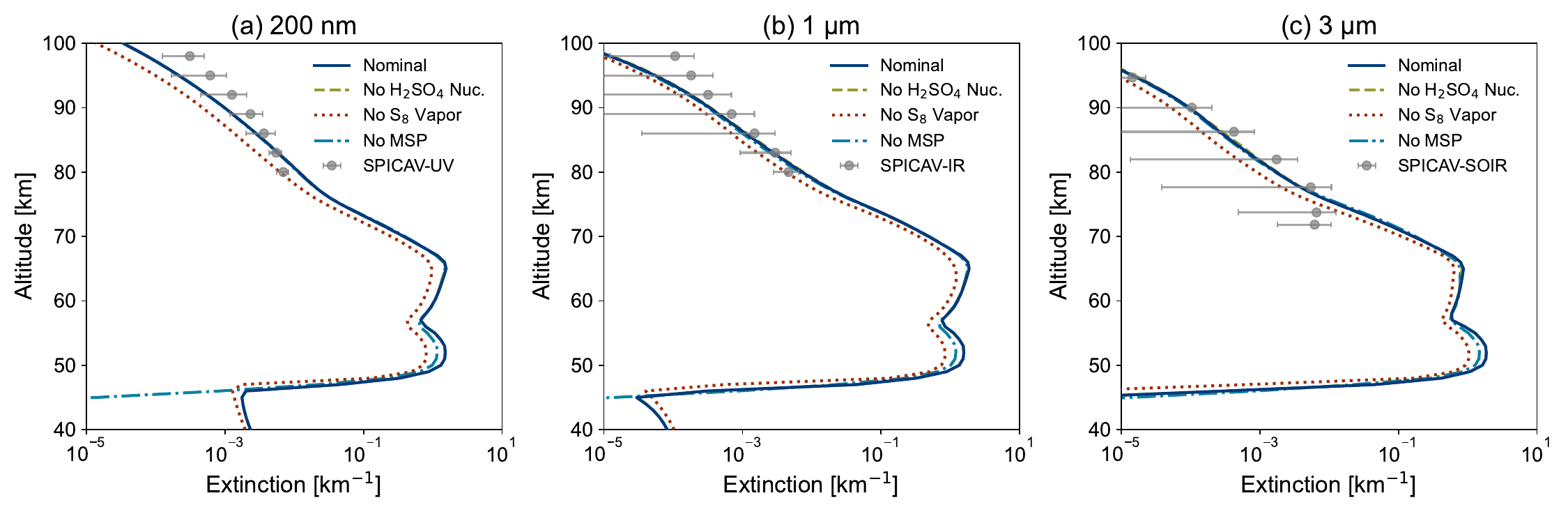}
\caption{Simulated vertical profiles of upper haze extinction calculated at the wavelength of (a) 200 nm, (b) 1 µm, and (c) 3 µm for each case, plotted with observed values. The observations of 200-nm and 1-µm-wavelength extinction profiles are taken from SPICAV-UV and -IR measurements \citep{Luginin_2024_Icarus}. The extinction profiles at the wavelength of 3 µm are taken from SPICAV-SOIR measurements \citep{Wilquet_2009_JGR, Wilquet_2012_Icarus}. Note that the nominal results are nearly identical to those obtained without H$_2$SO$_4$-H$_2$O homogeneous nucleation.}
\label{fig:hazeext}
\end{figure*}

For comparison with observations from the SPICAV instrument suite (UV, IR, and SOIR) onboard VEx, we derived extinction coefficients at three representative wavelengths: 200 nm, 1 µm, and 3 µm \citep{Luginin_2016_Icarus, Luginin_2024_Icarus, Wilquet_2009_JGR, Wilquet_2012_Icarus}. The calculation procedure is described in Appendix \ref{ap:deriv_ext}. The simulated extinction coefficients are consistent with the observations at each wavelength within observational uncertainty (Figure \ref{fig:hazeext}). SPICAV-UV is sensitive to sub-micron particles, while SPICAV-IR and -SOIR are sensitive to micron-sized particles. Therefore, the close agreement between our results and these multi-wavelength observations indicates that the model accurately represents particle abundances across a broad size range, from sub-micron to micron scales.

Table \ref{tab:summary} lists the simulated cloud top altitude, which is defined by unity cumulative optical thickness from the top of the atmosphere, and the optical thickness at a 1 µm wavelength. The cloud top is located at 70 km, which is in agreement with observed mid-latitude values ranging from 68 to 74 km at near-infrared wavelengths \citep{Haus_2014_Icarus, Haus_2013_PSS, Ignatiev_2009_JGRPlanets, Satoh_2021_Icarus}. The total cloud optical thickness is 29.2, consistent with typical values of 25 to 40 reported by near-infrared observations \citep{Grinspoon_1993_PSS, Haus_2013_PSS, Haus_2014_Icarus, Satoh_2009_JGR, Satoh_2021_Icarus}. Furthermore, the optical thickness of the upper cloud is 17.2, consistent with the range of 15 to 20 reported by \citet{Grinspoon_1993_PSS}.

\begin{deluxetable*}{lccccc}[h]
\label{tab:summary}
\tablewidth{0pt}
\tablecaption{Summary of cloud top altitude and opacity at 1 µm wavelength}
\tablehead{
\textbf{Case} & \textbf{\begin{tabular}[c]{@{}c@{}}Cloud top \\ altitude (km)\end{tabular}} & \textbf{\begin{tabular}[c]{@{}c@{}}Lower and middle \\ cloud opacity$^{\mathrm{\dagger}}$ \end{tabular}} & \textbf{\begin{tabular}[c]{@{}c@{}}Upper cloud \\ opacity$^{\mathrm{\dagger\dagger}}$ \end{tabular}} & \textbf{\begin{tabular}[c]{@{}c@{}}Total opacity \end{tabular}} &
\textbf{\begin{tabular}[c]{@{}c@{}}Relative \\ change$^{\mathrm{\dagger\dagger\dagger}}$\end{tabular}}
} 
\startdata
Nominal & 70 & 10.5 & 17.2 & 29.2 & - \\
No H$_2$SO$_4$ homo. nuc. & 70 & 10.5 & 17.1 & 29.0 & 1\% \\
No S$_8$ vapor & 69 & 5.7 & 11.8 & 18.4 & 37\% \\
No MSP influx & 70 & 8.1 & 16.9 & 26.4 & 10\% \\
Observations & 68--74$^{\mathrm{a}}$ & - & 15--20$^{\mathrm{b}}$ & 25--40$^{\mathrm{c}}$ & - \\
\enddata
\begin{tablenotes}
    \item[{$^{\mathrm{\dagger}}$}] {$^{\mathrm{\dagger}}$}The boundary between the middle and the upper clouds is set to 57 km \citep{Titov_2018_SSRv}, and the cloud opacity is calculated below this altitude.
    \item[{$^{\mathrm{\dagger\dagger}}$}] {$^{\mathrm{\dagger\dagger}}$}The upper cloud region is set to altitude ranges between 57 and 70 km \citep{Titov_2018_SSRv}.
    \item[{$^{\mathrm{\dagger\dagger\dagger}}$}] {$^{\mathrm{\dagger\dagger\dagger}}$}Relative decrease of total optical thickness compared to the nominal case.
    \item[{$^{\mathrm{a}}$}] {$^{\mathrm{a}}$}\citet{Ignatiev_2009_JGRPlanets}, \citet{Haus_2013_PSS}, \citet{Haus_2014_Icarus}, \citet{Sato_2020_Icarus}.
    \item[{$^{\mathrm{b}}$}] {$^{\mathrm{b}}$}\citet{Grinspoon_1993_PSS}.
    \item[{$^{\mathrm{c}}$}] {$^{\mathrm{c}}$}\citet{Grinspoon_1993_PSS}, \citet{Satoh_2009_JGR}, \citet{Satoh_2021_Icarus}, \citet{Haus_2013_PSS}, \citet{Haus_2014_Icarus}.
\end{tablenotes}
\end{deluxetable*}

\subsection{No H$_2$SO$_4$-H$_2$O Homogeneous Nucleation\label{subsec:resnohomonuc}}

As shown in Figure \ref{fig:sizedist2D}b, excluding H$_2$SO$_4$-H$_2$O homogeneous nucleation does not significantly change the particle size distribution in the nominal case. As a result, the simulated vapor profiles (Figure \ref{fig:vapor}), mass loading (Figure \ref{fig:mload_reff}a), and effective radius (Figure \ref{fig:mload_reff}b) are nearly identical to those of the nominal case. The upper haze profiles are also similar, supporting the conclusion that most haze particles form via S$_8$ homogeneous nucleation and subsequent heterogeneous nucleation of H$_2$SO$_4$ onto S$_8$ condensation nuclei. Consequently, the cloud optical thickness is nearly the same as that of the nominal case (Table \ref{tab:summary}). These results are consistent with previous studies showing that, under classical nucleation theory, homogeneous nucleation of H$_2$SO$_4$-H$_2$O plays only a minor role in Venus’ cloud formation \citep{McGouldrick_2023_PSJ}.

\subsection{No S$_8$ vapor\label{subsec:resnoS$_8$}}

\begin{figure*}[h]
\centering 
\includegraphics[width=0.7\textwidth]{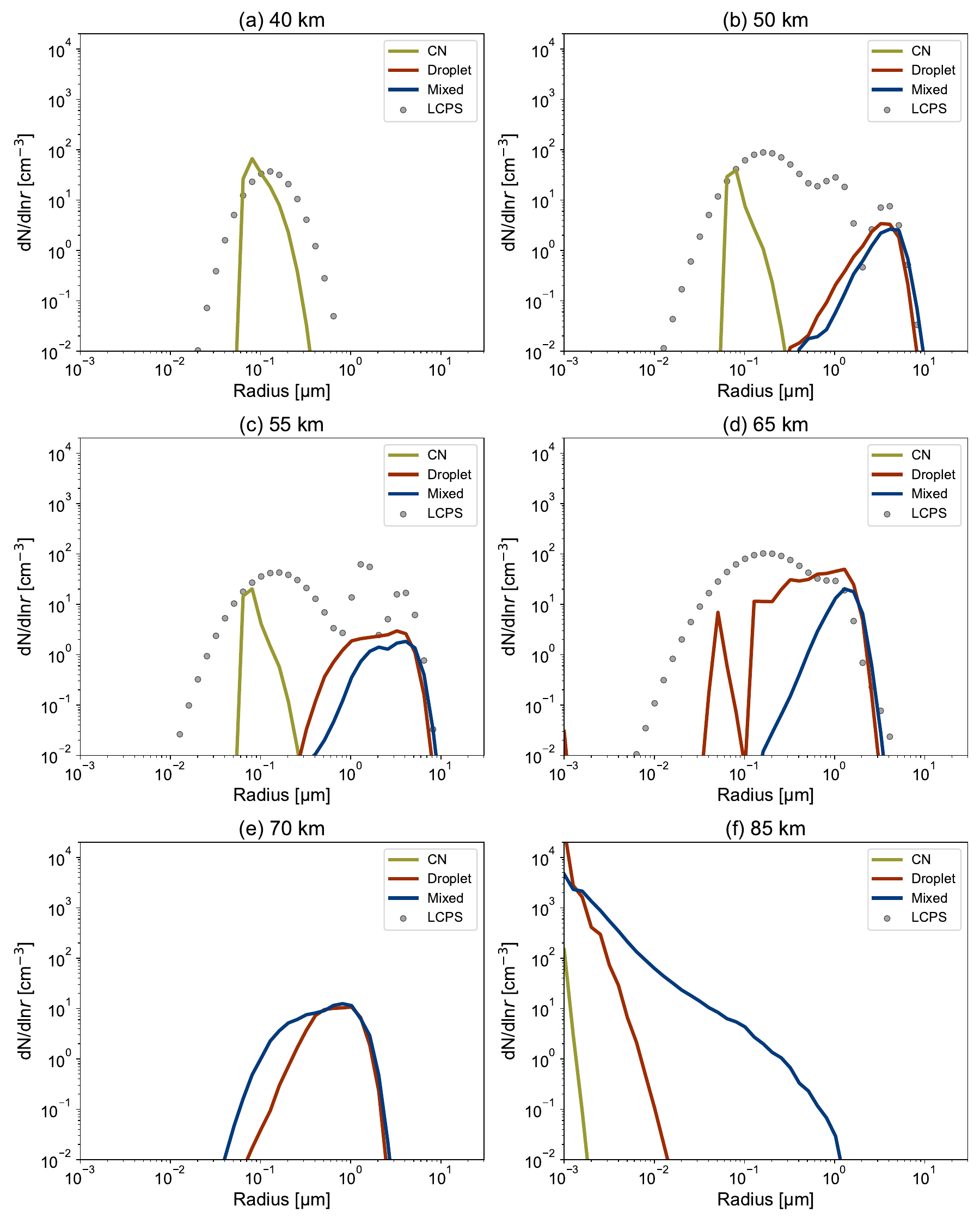}
\caption{Simulated size distribution of the CN particles (yellow), H$_2$SO$_4$-H$_2$O droplets (red), and mixed particles (blue) at altitudes of (a) 40 km, (b) 50 km, (c) 55 km, (d) 65 km, (e) 70 km, (f) 85 km in the case without S$_8$ vapor. The simulated distributions are compared with the LCPS in-situ measurements by \citet{Knollenberg_1980_JGR} (gray circles).}
\label{fig:noS8sizedist}
\end{figure*}

This scenario resulted in a particle size distribution completely different from that of the nominal case (Figures \ref{fig:sizedist2D}c and \ref{fig:noS8sizedist}). The primary reason for this difference is the absence of S$_8$ homogeneous nucleation in the upper cloud layer, as demonstrated in Figure \ref{fig:nucrate}b. In this region, the particle number density significantly decreases (Figure \ref{fig:noS8sizedist}d) compared to the nominal case (Figure \ref{fig:nomsizedist}d), particularly for particles smaller than $\sim$0.07 µm due to the lack of S$_8$ homogeneous nucleation. This scarcity of small particles also reduces the number density in the middle and lower cloud layers \added{(Figure \ref{fig:noS8sizedist}b and \ref{fig:noS8sizedist}c)}, since a substantial fraction of these clouds is seeded by particles settling from the upper cloud layer. \added{In addition, the pure H$_2$SO$_4$-H$_2$O droplets can be found across the cloud and haze layers \added{(Figure \ref{fig:noS8sizedist}b-f)}, since majority of them can grow without colliding with non-sulfuric-acid particles due to the absence of S$_8$ homogeneous nucleation.}

Consequently, mass loading decreases across all altitudes relative to the nominal case (Figure \ref{fig:mload_reff}a). In addition, since the reduced number of cloud particles weakens the condensation sink, the $\text{H}_2\text{SO}_4$ vapor abundance increases slightly above 60 km (Figure \ref{fig:vapor}a). The total optical thickness at 1 µm only reaches 18.4, approximately 40\% smaller than the nominal case (Table \ref{tab:summary}). This value falls well outside the observed range of 25 to 40 for Venus’ total optical thickness. This suggests that if the Venus cloud system were composed solely of H$_2$SO$_4$ and H$_2$O, it would be impossible to explain the observed cloud properties. Thus, homogeneous nucleation of S$_8$ appears necessary to reproduce the observed cloud optical thickness.

In this simulation, the upper haze still forms (Figure \ref{fig:hazeext}) from homogeneous nucleation of H$_2$SO$_4$-H$_2$O (Figure \ref{fig:nucrate}a). This nucleation process is enhanced by more than an order of magnitude compared to the nominal case because more H$_2$SO$_4$ vapor is available in the upper haze region (Figure \ref{fig:vapor}a). The increased H$_2$SO$_4$ vapor is caused by a weakened condensation sink due to the smaller amount of haze simulated in this case study. Enhanced nucleation produces a peak in particle number density at 1 nm, with a gradual decrease toward larger sizes (Figures \ref{fig:sizedist2D}c and \ref{fig:noS8sizedist}f), indicating a distinct steady-state size distribution for the upper haze in the absence of S$_8$. In this scenario, the haze extinction coefficient is generally consistent with the observations (Figure \ref{fig:hazeext}), although the 200-nm profile is slightly lower than the observed values. This slight discrepancy at 200 nm is due to the absence of sub-micron particle formation initiated by S$_8$ nucleation. In summary, while a reasonable amount of upper haze may still form without S$_8$, the main cloud layers cannot be sustained.

\begin{figure*}[h]
\centering 
\includegraphics[width=0.8\textwidth]{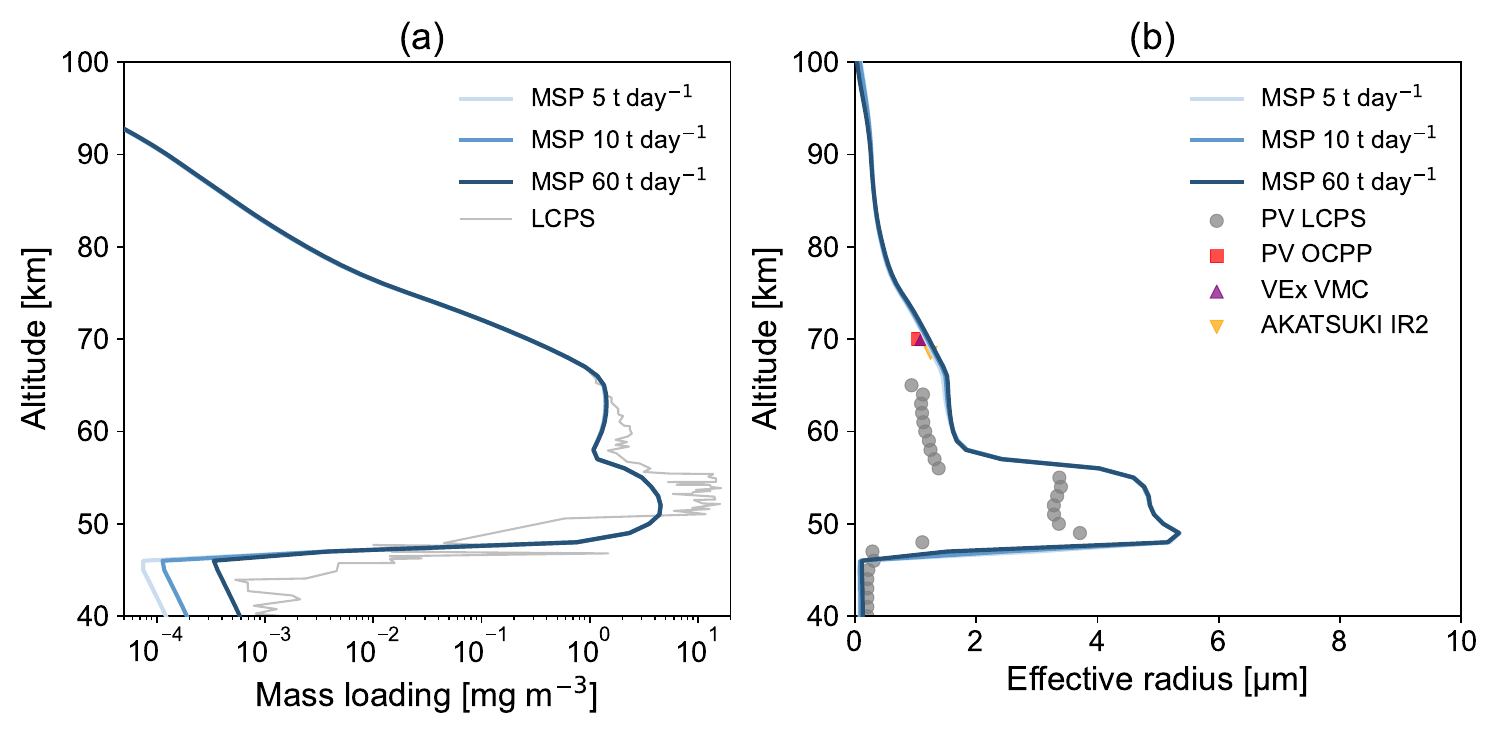}
\caption{Simulated vertical profiles of (a) mass loading, (b) effective radius without S$_8$ vapor for varying MSP injection fluxes from 5 to 60 t day$^{-1}$, plotted with observed values. The mass loading observation is taken from the PV LCPS measurements \citep{Knollenberg_1980_JGR}. The effective radius observations are also taken from PV OCPP \citep{Kawabata_1980_JGR}, VEx VMC \citep{Markiewicz_2018_Icarus}, and AKATSUKI IR2 \citep{Sato_2020_Icarus}.}
\label{fig:mload_reff_MSPdep}
\end{figure*}

To assess the sensitivity of the No S$_8$ case to the assumed meteoric ablation rate, we performed additional simulations in which the MSP ablation rate was varied between the lower and upper bounds reported by \citet{Karyu_2026_NatAstron}, 5 t day$^{-1}$ and 60 t day$^{-1}$, in addition to the nominal value of 10 t day$^{-1}$ used elsewhere in this study. Figure \ref{fig:mload_reff_MSPdep} shows the resulting mass loading and effective radius profiles for these three ablation rates. Within the lower and middle cloud layers, the mass loading decreases by only about 3\% at 5 t day$^{-1}$ and increases by 3\% at 60 t day$^{-1}$ relative to the nominal case. This sensitivity to MSP influx is consistent with a recent microphysics simulation by \citet{Karyu_2026_NatAstron}, which reported an 8\% increase in mass loading when they increased MSP influx from 5 t day$^{-1}$ to 100 t day$^{-1}$. Similarly, no significant change is observed in the effective radius. Since this range spans the realistic bounds on the MSP ablation rate, we conclude that the results of the No S$_8$ case are not strongly sensitive to the chosen MSP ablation rate.

\subsection{No MSP influx\label{subsec:resnolowerhaze}}

This simulation allows us to assess the contribution of the lower haze to cloud formation. Without lower-haze particles supplied by MSP influx below the cloud deck \citep{Karyu_2026_NatAstron}, the mass loading in the lower and middle cloud layers decreases by approximately $\sim$30\% compared to the nominal case. The optical thickness of the lower and middle clouds decreases by 23\%, resulting in a 10\% decrease in the total optical thickness compared to the nominal case (Table \ref{tab:summary}). 

Our results suggest that MSP injection does not directly affect cloud structure, but instead acts primarily through lower haze formation. Gas VMR (Figure \ref{fig:vapor}) and nucleation-rate profiles (Figure \ref{fig:nucrate}) indicate that removing MSPs does not strongly perturb the $\text{H}_2\text{SO}_4$ and $\text{H}_2\text{O}$ vapor profiles, nor the $\text{H}_2\text{SO}_4$–$\text{H}_2\text{O}$ homogeneous nucleation rate. The no-MSP case produces a noticeable increase in $\text{S}_8$ vapor near 58 km. However, the $\text{S}_8$ homogeneous nucleation rate drops sharply below $\sim$60 km, and the heterogeneous nucleation rate is likewise very low in this region. This indicates that the additional $\text{S}_8$ vapor near 58 km is unlikely to provide a significant compensating source of new particles in the lower cloud.

Heterogeneous nucleation above $\sim$90 km decreases as a direct consequence of removing MSP condensation nuclei, while extinction profiles in the upper atmosphere do not show a large corresponding reduction at these altitudes. This supports the interpretation that the 10–11\% decrease in total optical thickness is not driven by a compensating or indirect response in the upper haze. In fact, the extinction profile is nearly identical in the upper cloud region, as seen in Figure \ref{fig:hazeext}, suggesting that the slight change of the nucleation rate caused by excluding MSPs does not propagate to lower altitudes, whereas the decrease in the middle and lower clouds is substantial. Thus, the no-MSP case provides an approximate estimate of the lower haze's contribution to cloud formation.

The near-total absence of sub-micron particles in the lower and middle cloud layers (Figure \ref{fig:sizedist2D}d) indicates that S$_8$ particles descending from the upper cloud layer are not recycled as CN after they evaporate at the cloud base. The microphysical properties of photochemical CN and lower haze particles were not separated from one another in previous studies \citep{Gao_2014_Icarus, Imamura_2001_JAtmosSci, Karyu_2024_PSJ, McGouldrick_2023_PSJ}. Instead, the photochemical CN (assumed to be S$_8$) was treated as involatile and was therefore recycled through droplet evaporation and subsequent upward transport. Our results call this assumption into question, suggesting that if the photochemical CN is indeed composed of a volatile sulfur allotrope, then it is not a sustainable source of recycled nuclei for the lower clouds.

\section{Discussion}\label{sec:discussion}
\subsection{Cloud formation scenario\label{subsec:scenario}}
In this section, we estimate the contribution of each type of nucleus to the total cloud optical thickness by comparing the results of our case studies (Table \ref{tab:summary}). The contribution of H$_2$SO$_4$-H$_2$O homogeneous nucleation is minimal, as its exclusion changes the total optical thickness by only 1\% compared to the nominal case. In contrast, removing S$_8$ vapor decreases the total optical thickness by 37\%. However, this value cannot be interpreted as the direct contribution of S$_8$ nucleation pathway, because the removal of S$_8$ enhances H$_2$SO$_4$ nucleation, which then partly compensates for the loss of S$_8$-initiated cloud formation.

Removing the MSP influx decreases the total optical thickness by 10\%. This can be considered a proxy of the lower haze’s contribution, because its supply to the lower clouds is decoupled from the nucleation processes occurring above the middle cloud layer, as shown by previous studies \citep{McGouldrick_2007_Icarus, McGouldrick_2017_EPS}, and also discussed in the previous Section \ref{subsec:resnolowerhaze}. Given that our study considers only three types of CN, the contribution of S$_8$ can be inferred by subtracting the contributions from the other two sources from the total. The combined contribution of H$_2$SO$_4$ nuclei (1\%) and the MSP (10\%) is 11\%. Therefore, the remaining 89\% of the total optical thickness can be attributed to cloud formation initiated by S$_8$ nucleation.

\begin{figure*}[h]
\includegraphics[width=\textwidth]{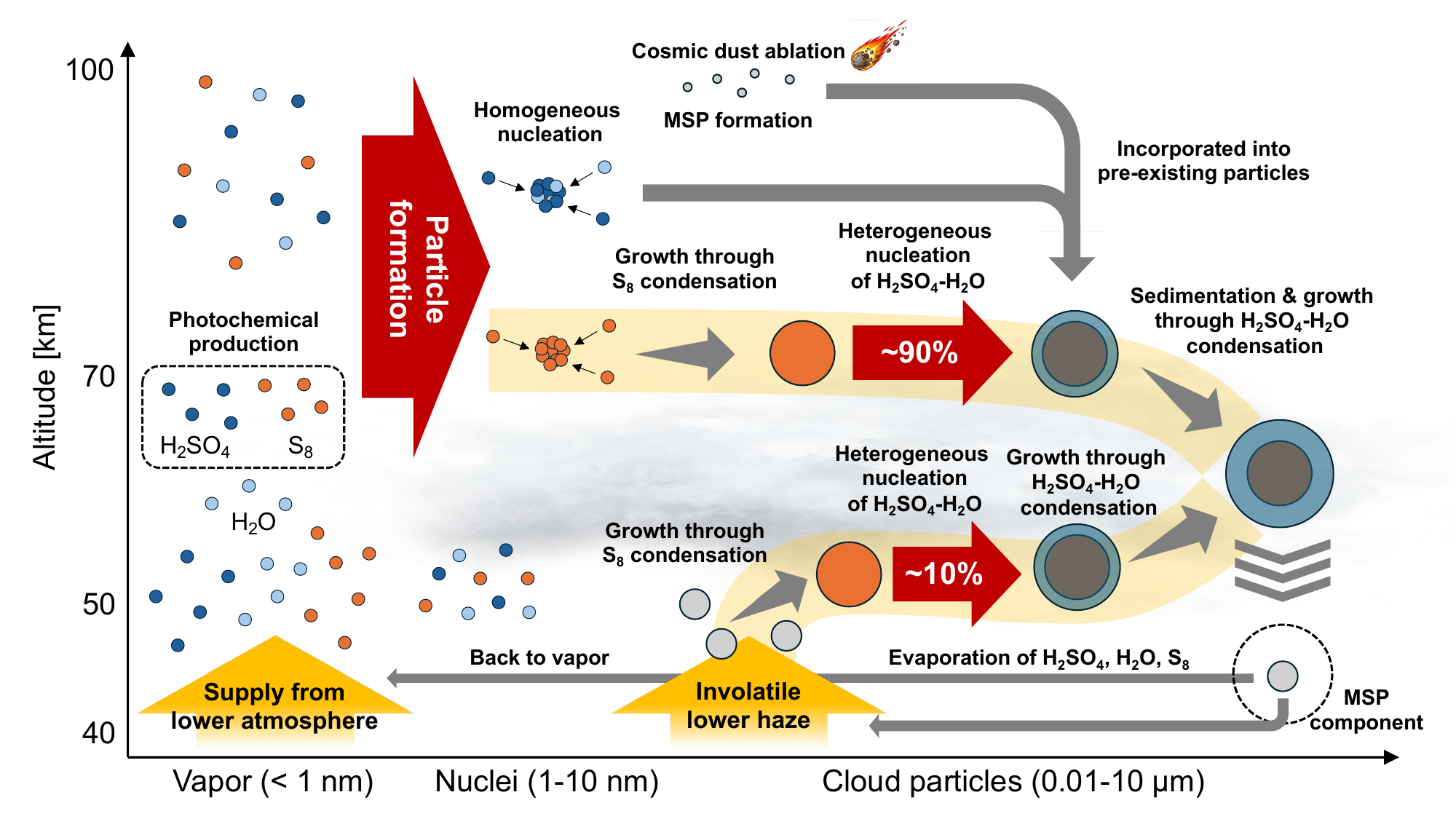}
\caption{Sketch of the cloud cycle proposed in this study. The blue, light blue, orange, and grey circles indicate H$_2$SO$_4$, H$_2$O, S$_8$, and MSP-derived component, respectively. }
\label{fig:cloudcycle}
\end{figure*}

Based on our findings, we propose the following cloud formation scenario, summarized in Figure \ref{fig:cloudcycle}. The primary source of CN is the homogeneous nucleation of S$_8$ vapor in the upper cloud layer. These CN are immediately activated into H$_2$SO$_4$-H$_2$O droplets via H$_2$SO$_4$-H$_2$O heterogeneous nucleation due to high supersaturation of H$_2$SO$_4$, and this source accounts for $\sim$90\% of the total optical thickness of the cloud. These droplets grow via H$_2$SO$_4$-H$_2$O condensation to become $\sim$1 µm particles and then sediment into the middle cloud layer. As they keep sedimenting, the droplets grow larger, eventually becoming the large Mode 3 particles observed in the lower and middle clouds.

The lower haze particles also play a non-negligible role, acting as CN for the lower and middle cloud layers and accounting for $\sim$10\% of the total optical thickness. These particles ultimately originate from cosmic dust ablation and subsequent MSP formation, as shown in \citet{Karyu_2026_NatAstron}. The MSPs are incorporated into H$_2$SO$_4$ droplets in the upper haze layer and sediment through the haze and cloud layers within these droplets. Upon reaching the cloud bottom, both H$_2$SO$_4$ and S$_8$ evaporate, leaving behind only the involatile olivine originating from the MSP, which eventually forms the lower haze particles. These lower haze particles are then transported back into the cloud layer and recycled as CN. 

The small optical impact of $\text{H}_2\text{SO}_4$–$\text{H}_2\text{O}$ homogeneous nucleation in the nominal case does not reflect an inherently weak pathway, but rather efficient scavenging by the pre-existing $\text{S}_8$-derived population. Coagulation is the fastest process above 80 km (Figure \ref{fig:timescale}a), where $\text{S}_8$ particles grown to $\sim$0.01 µm (Figures \ref{fig:nomsizedist}d and \ref{fig:nomsizedist}e) provide an abundant sink that removes newly nucleated $\text{H}_2\text{SO}_4$–$\text{H}_2\text{O}$ droplets before they can grow via condensation. In the no-$\text{S}_8$ case, this sink is largely absent, allowing $\text{H}_2\text{SO}_4$–$\text{H}_2\text{O}$ nuclei to survive coagulation and grow, which enables this pathway to act as a compensating particle source. This shift is reflected in the nuclei size distribution, which peaks at 0.01 µm in the nominal case but decreases monotonically from 1 nm in the no-$\text{S}_8$ case (Figure \ref{fig:noS8sizedist}f). Thus, $\text{H}_2\text{SO}_4$–$\text{H}_2\text{O}$ homogeneous nucleation is negligible when outcompeted by coagulation onto $\text{S}_8$-derived particles, but becomes an effective source once that population is removed.

\subsection{Implication for cloud particle composition\label{subsec:cloudcomp}}
Within the cloud layer, our nominal model shows that solid $\text{S}_8$ particles reach an integrated number density over $\sim$1 cm$^{-3}$ at sizes above 2 µm, where the Mode 2 and Mode 3 distributions usually intersect (Figures \ref{fig:nomsizedist}b and \ref{fig:nomsizedist}c). This may help account for the PV LCPS observations. \citet{Knollenberg_1980_JGR} reported the existence of Mode 3 particles with high aspect ratios in the lower and middle clouds, suggesting that they were composed of a solid crystalline material. Sulfur allotropes are a strong candidate for this material, as they are in the solid phase under Venus cloud conditions \citep{Lyons_2008_JSulfurChem}. 

Our model shows that solid particles can grow to sizes comparable to those of Mode 3 particles. This is further supported by gas chromatography experiments from the Vega probe missions, which suggested the presence of reduced sulfur components in the clouds \citep{Krasnopolsky_1985_PSS, Krasnopolsky_1989_Icarus, Mukhin_1987_AdvSpaceRes}. Therefore, we propose that the crystalline, high-aspect-ratio particles observed by PV could be composed of solid sulfur allotropes, \added{which coexist with mixed particles coated with H$_2$SO$_4$-H$_2$O liquid shell}.

\subsection{Open questions and future perspectives\label{subsec:perspective}}
Our results indicate that S$_8$ is a key component of the Venus clouds and that the observed cloud structure cannot be reproduced without its contribution. In addition, other forms of sulfur allotropes (not only S$_8$ but also S-S$_7$) can exist in the Venus atmosphere, as discussed by \citet{Lyons_2008_JSulfurChem}. However, the physical properties of both gaseous and solid sulfur allotropes are poorly constrained, especially under the Venus atmospheric conditions. To better understand the cloud formation processes on Venus, this knowledge gap must be addressed. We have identified the following key areas where experimental data are critically needed:

\begin{itemize}
    \item[(i)] \textit{Saturation vapor pressure of sulfur allotrope vapor at low temperatures.} The saturation vapor pressure of S$_8$ used in current models is an extrapolation from room-temperature experimental data. Since the homogeneous nucleation rate strongly depends on the degree of supersaturation, this uncertainty may result in order-of-magnitude differences in the calculated rates. As our work shows, homogeneous nucleation is most important at temperatures far below room temperature, where experimental data are currently missing and urgently needed.

    \item[(ii)] \textit{Contact angle of H$_2$SO$_4$ on solid sulfur.} This parameter is crucial for accurately simulating the heterogeneous nucleation process, as it determines how efficiently a CN can be activated into an H$_2$SO$_4$ droplet. This effect is therefore critical for simulating the initial step of droplet formation throughout the cloud layers. To date, no experimental data for this contact angle are available, despite its importance. \citet{Young_1983_Icarus} qualitatively showed that sulfur allotropes are insoluble in sulfuric acid, suggesting a contact parameter less than unity. Therefore, in addition to experiments, a parameter study against the contact parameter should be the focus of future work to understand the connection between the sulfur allotrope's physical properties and the observed cloud structure.

    \item[(iii)] \textit{Condensation of sulfur allotrope vapor onto H$_2$SO$_4$ droplets.} Whether sulfur can condense onto existing H$_2$SO$_4$ droplets is critical for simulating both the cloud composition and the abundance of sulfur allotrope gases. In our model, the high abundance of S$_8$ vapor above 60 km (Figure \ref{fig:vapor}) partly reflects the assumption that this process is prohibited. Although previous observations suggest that upper cloud particles are spherical and coated in liquid H$_2$SO$_4$ \citep{Hansen_1974_JAtmosSci, Kawabata_1980_JGR, Markiewicz_2018_Icarus}, another study argued for the possibility of S$_8$ condensation in the cloud layers \citep{Young_1983_Icarus} in the lower and middle clouds. To constrain the composition of the Venus clouds, the possibility of sulfur condensation onto liquid H$_2$SO$_4$-H$_2$O droplets should be explored in future experimental studies.
\end{itemize}

In addition to these physical properties, sulfur chemistry plays an important role in cloud formation. \citet{Lyons_2008_JSulfurChem} shows that the saturation vapor pressure of different sulfur allotropes can vary by orders of magnitude; specifically, smaller molecules (e.g., S$_2$, S$_3$) have a lower saturation vapor pressure and can therefore nucleate or condense more efficiently. Since our model assumes that all sulfur consists of S$_8$ and does not include detailed sulfur chemistry, the nucleation rate may be underestimated. Furthermore, our model uses a simple stoichiometric production ratio of one sulfur molecule per two H$_2$SO$_4$ molecules \citep{Imamura_2001_JAtmosSci}, whereas photochemical models predict that the production rate of sulfur aerosol is similar to H$_2$SO$_4$ in the upper cloud region \citep{Zhang_2012_Icarus}. Therefore, investigating the connection between sulfur chemistry and cloud microphysics is a critical next step.

Finally, we outline prospects for the upcoming Venus missions. The VenSpec spectrometer suite on board ESA’s EnVision mission \citep{ESA_2023_envision} plans to observe the Venus clouds at different wavelengths ranging from UV to near infrared. VenSpec-U \citep{Conan_2024_SPIE} will observe the UV spectra at the cloud top with high resolution to elucidate the nature of the unknown UV absorber \citep[e.g.,][]{Pollack_1980_JGR}. \citet{Toon_1982_Icarus} suggested that the observed UV feature can be reproduced by sulfur allotropes incorporated in cloud droplets. Our results support this idea because the clouds should contain S$_8$ as a core to reproduce the observed cloud opacity. On the other hand, the iron species may also contribute to the UV absorption \citep{Jiang_2024_SciAdv, Egan_2025_ACS}. A recent study by \citet{Karyu_2026_NatAstron} suggested that these iron species can be sourced into the cloud layers by MSP influx and the subsequent lower haze formation. Because these two sources originate from distinct processes, they are mutually compatible. Therefore, we recommend that future observations and theoretical models account for multiple UV-absorbing species. VenSpec-H will observe the cloud layer at near infrared wavelength, including polarization signals from the cloud top \citep{Neefs_2025_ActaAstro}. As previously demonstrated \citep{Hansen_1974_JAtmosSci, Kawabata_1980_JGR}, polarization data can be used to derive the size and refractive index of the cloud particles, which is primary information to understand cloud microphysics and composition. Our model provides a detailed dataset of cloud microphysical properties and composition simulated from the most fundamental processes, enabling future comparisons with these observations to constrain Venus’ cloud cycle. 

Furthermore, the mass spectrometer onboard NASA’s DAVINCI probe will observe trace gas abundances, including H$_2$SO$_4$ and sulfur allotropes (S-S$_8$) \citep{Garvin_2022_PSJ}, both primary components of the Venus clouds. In particular, as demonstrated in our study, sulfur allotropes play a key role in cloud formation. Therefore, constraining their abundance throughout the cloud deck will help us understand the cloud formation processes, since there has been no direct measurement of sulfur allotropes in the cloud layer.

\section{Conclusion}\label{sec:conclusion}
We investigated the fundamental origins of the Venus clouds by developing a 1-D microphysics model that self-consistently simulates cloud formation from the vapor phase, including S$_8$. By comparing simulations with different sources of condensation nuclei—photochemically produced S$_8$, H$_2$SO$_4$, and MSPs sourced by cosmic dust ablation—we assessed their relative contributions to the global cloud system.

Our nominal model incorporates all three CN sources and successfully reproduces a wide range of observational constraints, including the cloud structure, gas abundance profiles, mass loading, and optical thickness. This indicates that the self-consistent particle formation framework presented in this study, which directly calculates vapor-to-particle conversion, can successfully simulate a realistic Venus cloud structure. Timescale analysis reveals the physical processes governing this cloud structure. Homogeneously nucleated S$_8$ particles near 67 km grow rapidly because S$_8$ condensation dominates at this altitude. These particles subsequently undergo heterogeneous nucleation and eventually become Mode 1 particles via condensation and coagulation growth in the upper cloud region. This provides a pathway from the particle formation to Mode 2 particles. Finally, the maximum sizes of Mode 2 and 3 particles are set by the competition between transport (eddy diffusion and sedimentation) and H$_2$SO$_4$ condensation. 

The key findings from our sensitivity studies reveal a clear hierarchy among the cloud formation mechanisms. We found that homogeneous nucleation of H$_2$SO$_4$-H$_2$O has a negligible impact on the overall cloud opacity. Conversely, lower haze particles are a significant source of CN for the lower and middle cloud decks, accounting for nearly 30\% of the mass and 20\% of the opacity at 48–57 km. This represents a $\sim$10\% contribution to the total cloud opacity. Our results demonstrate that the homogeneous nucleation of S$_8$ vapor in the upper atmosphere is the dominant mechanism responsible for sustaining the massive cloud deck, accounting for an estimated $\sim$90\% of the total cloud opacity. Without this photochemical source of S$_8$ particles, the simulated cloud optical thickness is reduced by nearly 40\%, well below observed values. This finding establishes that sulfur allotropes are a critical driver of the entire Venus cloud cycle. Furthermore, our results suggest that sulfur allotrope particles can form in the lower and middle cloud layers. As sulfur allotropes likely exist in the solid phase, this may provide an explanation for crystalline particles with high aspect ratios found by the PV LCPS. 

Future progress in understanding Venus’ atmosphere will depend heavily on laboratory experiments to better constrain key physical and chemical properties of sulfur allotropes under Venus’ conditions. Specifically, measurements of saturation vapor pressure at low temperatures, the contact angle of H$_2$SO$_4$ on solid sulfur, and the potential for S$_8$ to condense onto sulfuric acid droplets are urgently needed to reduce uncertainties in microphysical models and refine our understanding of the cloud life cycle.

Furthermore, by comparing our cloud model with future observations, we can advance our understanding of Venus’ cloud formation. Key parameters for comparison with our simulations include cloud microphysical properties and composition measured by the VenSpec suite onboard the EnVision mission and sulfur allotrope abundances measured by the DAVINCI probe.

\begin{acknowledgments}
This study was supported by the Japan Society for the Promotion of Science (JSPS) (KAKENHI Grants JP22H00164, JP23KJ0201, JP23K25932, JP24K21561, JP25K01051, and JP26KJ0117), Fund for the Promotion of Joint International Research (No. JP22K21344) from the JSPS, JST FOREST Program (Grant JPMJFR212U, Japan), and the International Joint Graduate Program in Earth and Environmental Sciences (GP‐EES) of Tohoku University. H.K. thanks Dr. Takanori Kodama and his group members for fruitful discussions on the Venus atmospheric science. We acknowledge the use of LLM \citep[Google Gemini,][]{Google_gemini_2026} for editing the manuscript.
\end{acknowledgments}

\begin{contribution}

H.K. conceptualized the study, developed the model, performed the simulations and analysis, and wrote the original draft. T.K., Ann.M., Arn.M., and S.V. contributed to the development and validation of the model. Ann.M. also provided specialized insights into cloud microphysics and nucleation processes. N.T., S.R., A.C.V., and M.C. provided supervision for the project. All authors contributed to the writing and editing of the manuscript.


\end{contribution}

%

\software{SPECK \citep{Karyu_2025_EaSpSci}, PyMieScatt \citep{Sumlin_2018_JQSRT}, Google Gemini \citep{Google_gemini_2026}}

\appendix

\section{Derivation of Process Timescales}
\label{ap:timescale}

To identify the process that governs particle transport and growth at a given altitude and particle size (Figure~\ref{fig:timescale}), we compute the characteristic timescale of each process included in the model: eddy diffusion, sedimentation, coagulation, and condensation/evaporation. At each altitude and radius, the process with the shortest timescale is taken to be the governing mechanism.

\subsection{Eddy diffusion timescale}

Vertical transport by atmospheric eddies is one of the primary mechanisms competing with particle growth and gravitational settling in determining the vertical distribution of particles. To quantify how efficiently a given altitude region is mixed by this process, we define the eddy diffusion timescale as the characteristic time required to transport particles across one atmospheric scale height, using the eddy diffusion coefficient shown in Figure \ref{fig:atmoscond}b:
\begin{equation}\label{eq:eddyts}
    \tau_{\rm eddy} = \frac{H^2}{K_{\rm eddy}}
\end{equation}

\noindent
where $H$ is the atmospheric scale height (m), obtained from the hydrostatic and ideal-gas relations as follows:

\begin{equation}\label{eq:scaleheight}
    H = \frac{k_\mathrm{B}T}{M_{\rm air}\,g}
\end{equation}

\noindent
where $M_{\rm air}$ ($\mathrm{kg}$) is the molecular mass of the background CO$_2$ atmosphere.

\subsection{Sedimentation timescale}

Sedimentation removes particles from a given altitude at a rate that depends strongly on particle size, and is therefore a key process in shaping the vertical particle size distribution. To place sedimentation on the same footing as eddy diffusion, we define the sedimentation timescale as the time required for a particle to settle across one scale height, using the same length scale $H$ as in Equation~\eqref{eq:scaleheight}:

\begin{equation}
    \tau_{\rm sed}(r) = \frac{H}{w_{\rm sed}(r)}
\end{equation}

The sedimentation velocity $w_{\rm sed}(r)$, which accounts for Stokes drag with the Cunningham slip-flow correction, is defined in Equation~\ref{eq:c3_wsed}. Because $\tau_{\rm sed}$ decreases rapidly with increasing particle radius, this timescale is particularly important for identifying the size at which particles transition from being well-mixed by eddy diffusion to being efficiently removed by sedimentation.

\subsection{Coagulation timescale}

Coagulation redistributes particle mass toward larger sizes through collisions, and can act either as a sink for a given size bin or as a source for larger bins, depending on the relative sizes of the colliding particles. Only collisions with particles of equal or larger radius result in a net loss of particles from bin $i$, since our size grid is constructed such that particle volume doubles between adjacent bins. Thus, collisions with smaller particles instead simply add mass to the particle without moving it out of its bin. We therefore define the coagulation timescale of a particle of radius $r_i$ as the inverse of its total loss rate due to coagulation with particles of equal or larger radius, as follows:

\begin{equation}
    \tau_{\rm coag}(r_i) = \left[\sum_{r_j \ge r_i} K(r_i,r_j)\,N(r_j)\right]^{-1}
    \label{eq:tau_coag}
\end{equation}

\noindent
where $N(r_j)$ ($\mathrm{m^{-3}}$) is the total number density of particles, summed over all particle types, in size bin $j$, and $K(r_i,r_j)$ ($\mathrm{m^3\,s^{-1}}$) is the coagulation kernel between particles of radius $r_i$ and $r_j$. The kernel is calculated as the sum of contributions from Brownian diffusion and gravitational collection, as described in \citet{Karyu_2025_EaSpSci}.

\subsection{Condensation/evaporation (growth) timescale}

Finally, we quantify how quickly a particle's radius changes due to mass exchange with the surrounding vapor phase, since this growth (or shrinkage) competes directly with the transport processes described above in setting the size at which particles are found at a given altitude. The condensation and evaporation timescales represent the time for a particle of a given radius $r$ to grow or shrink at its current growth rate. Therefore, a particle-growth timescale evaluated locally at each radius, rather than a measure of vapor depletion in the background atmosphere:

\begin{equation}\label{eq:condts}
    \tau_{\rm cond}(r) = \frac{r}{dr/dt}
\end{equation}

\noindent
where $dr/dt$ is the particle growth rate, evaluated using the formulation of \citet{Jacobson_2005_Book}. When $dr/dt$ is negative, the corresponding evaporation timescale $\tau_{\rm evap}(r)$ is defined analogously, with $\tau_{\rm evap}(r) = -r/(dr/dt)$.

\section{Derivation of extinction coefficient}\label{ap:deriv_ext}
We derived aerosol extinction coefficients using Mie scattering theory. We used the open-source software PyMieScatt \citep{Sumlin_2018_JQSRT} for Mie scattering calculations. \added{Both real and imaginary parts of} refractive indices were taken from \citet{Palmer_1975_AppOpt} for H$_2$SO$_4$-H$_2$O solution and \citet{Tian_2010_EPSL} for solid S$_8$. Since metal species provided by MSPs likely form metal sulfate in sulfuric acid particles, we adapted the refractive index of 1.56 to represent these dissolved metal species. This value well represents reported values for dominant components, such as ferric sulfate (1.56) and magnesium sulfate (1.552) \citep{Lide_1995_CRC}. \added{We include only the real part of the refractive index for metal species since the imaginary part is not available in the literature.} The total \added{complex} refractive index of the sulfuric acid solution is calculated based on the volume-average refractive index mixing rule \citep{Jacobson_2005_Book}. For mixed particles, we assumed a core–shell structure consisting of an insoluble S$_8$ core and a sulfuric acid shell with metal sulfate inclusions.

%

\bibliography{MyBib}{}
\bibliographystyle{aasjournalv7}



\end{document}